%% file: paper.tex
\documentclass[twocolumn,floatfix,twocolappendix]{aastex701}

\input{paper_macros}   
\input{gulls_macros}    

\newcommand{\code}[1]{\texttt{#1}}
\newcommand{\dchisq}{\ensuremath{\Delta\chi^2}}
\newcommand{\Rom}{\textit{Roman}}

\shorttitle{BinML: partial-light-curve anomaly triage}
\shortauthors{Bhatia}

\begin{document}

\title{BinML: Detectability-Conditioned Anomaly Triage for Synthetic \\
\textit{Roman}-like Partial Light Curves}

\author[0009-0007-4447-6325]{Kunal Bhatia}
\affiliation{Independent Researcher}
\email{kunal29bhatia@gmail.com}

\begin{abstract}
\Rom{}'s Galactic Bulge Time-Domain Survey will yield more microlensing light curves than anyone can inspect, and
their anomalies must be found while the events are in progress. We present \textbf{BinML}, a compact network that
classifies partial \Rom{}-like light curves in three bands into six classes, including one for detectable
binary-lens anomalies. Two labelling choices make the task well posed. Labels are conditioned on an adopted
detectability policy, so a binary whose perturbation falls below its thresholds is labelled a single lens, and on the
part of the season already observed, so a binary's label moves from flat to single lens to anomaly as evidence
arrives. On complete synthetic seasons BinML recovers $\bmlCompletenessPct\%$ of detectable anomalies at purity
$\bmlPurity$. Revealed half a day at a time in F146, it alerts within the season on $\bmlCascDetFrac\%$ of eligible
binaries and before a truth-informed anomaly onset on only $\bmlCascPrematurePct\%$. On RMDC26, an independent
simulation of the survey, the released model fails, mostly because our training seasons lack the survey's F146
observing pauses: per simulated event it flags $\bmlGullsFaShipped\%$ of single lenses. Fine-tuning on the measured
pauses with finite-source single lenses lowers this to $\bmlGullsFaCombined\%$ and raises planetary recall; RMDC26
guided the choice of that checkpoint, so these values are optimistic. All results are synthetic benchmarks that
depend on the adopted detectability floor and anomaly prevalence; they are not yield forecasts. Code, weights and
artifacts are public.
\end{abstract}


\section{Introduction}\label{sec:intro}

Gravitational microlensing complements other planet-detection methods because it responds to a
lens's mass rather than its light. It is sensitive to cold, low-mass planets far from their host
stars and to unbound planetary-mass objects drifting through the Galaxy---populations that transit
and radial-velocity surveys, biased toward hot and close-in planets, recover less readily
\citep{Mao1991,GouldLoeb1992,Suzuki2016}. The Nancy Grace \Rom{} Space Telescope will exploit
this sensitivity systematically. Its Galactic Bulge Time-Domain Survey (GBTDS) will monitor the
crowded bulge fields at high cadence in the near-infrared. It is predicted to detect of order a
thousand bound planets and to constrain the free-floating planet mass function
\citep{Spergel2015,Penny2019,Johnson2020,Sumi2023,Gaudi2012}, and the same data will yield
transiting planets \citep{Wilson2023}. In its design
\citep{ROTAC2025,STScI2025GBTDS}, the wide F146 filter samples the light curve every
$\sim12$~minutes; two auxiliary bands, F087 and F213, add colour information on staggered
$\sim$6-hour cycles.

That sensitivity brings an operational problem of scale. Genuine microlensing events are a small
minority of the survey light curves, detectable binary-lens anomalies are rarer still, and fitting
a full binary-lens model to every source is impractical. A cheap classifier can therefore rank
which partial light curves deserve inspection or detailed modelling. Timing matters to that task:
before a caustic perturbation appears, a binary lens can resemble an ordinary single lens. A model
evaluated only on complete seasons can assign an anomalous label before the evidence that defines
it has entered the observed window. Existing rapid-response systems already show the value of
low-latency anomaly detection in microlensing \citep{Udalski2003,Dominik2007,Dominik2008,Tsapras2009}.
Here we ask a narrower question: as an eligible synthetic binary is progressively revealed, when
does the classifier first cross an anomaly threshold relative to a truth-informed onset?

Machine learning has already been used at the scale relevant to microlensing surveys.
\citet{Wyrzykowski2015} searched 150 million OGLE-III sources and classified 3,718 candidates, while
\citet{Husseiniova2021} applied a machine-learning search to roughly 700 million VVV light curves;
both were completed-data searches. The random-forest microlensing classifier of \citet{Godines2019} and neural networks on
ground-based photometry \citep{Mroz2020} address related classification tasks. KMTNet's completed-event finder \citep{Kim2018EventFinder} and the subsequent
\textsc{AnomalyFinder} analyses \citep{Zang2022}, which search residuals from fitted single-lens
models, demonstrate systematic event and anomaly discovery in real survey data. For simulated high-cadence \Rom{} light curves,
\citet{Khakpash2021} developed morphology and model-fit features intended for rapid classification.
In the alert-broker setting, Fink's LIA module
performs real-time microlensing classification but does not include a binary-anomaly class
\citep{Moller2021}. For \Rom{}, \citet{Zhang2021} demonstrated real-time posterior inference for a
known binary-lens event; that is downstream parameter inference, not discovery in the full stellar
stream. Most closely, \citet{CrispimRomao2025} evaluated an isolation-forest alarm on drip-fed
synthetic LSST light curves containing microlensing, binary lenses, and variables. Their online
stage separates signal from constant sources and their physical classification is offline; our
contribution is a supervised six-class \Rom{}-like model with time-dependent labels. Related
time-domain work also studies early classification of explosive transients
\citep{Muthukrishna2019}. Architecturally we use standard time-series transformer components
\citep{Astromer2023,Vaswani2017}, and our evaluation shares the prior-shift concern highlighted by
PLAsTiCC \citep{Hlozek2020}.

Across this work we find no trained classifier that combines all of the elements BinML needs:
multi-band \Rom{}-cadence input, a binary and planetary anomaly class evaluated alongside the
variable-star populations that contaminate it, operation on partial rather than completed light
curves, and released weights. The searches above are single-band, completed-data, or
binary-blind; the \Rom{}-specific work stops at feature definition or at downstream inference
for an already-identified event. To our knowledge BinML is the first released model to occupy
that combination, which is what the rest of this paper evaluates.

This paper makes four contributions. First, we introduce \emph{detectability-conditioned labelling}
(\S\ref{sec:sims}): events are labelled by whether they cross adopted synthetic thresholds. Second, we build a
\emph{partial-light-curve cascade} (\S\ref{sec:cascade}) by making each label a function of how much of the season
has been revealed. Third, we evaluate the model at synthetic survey scale (\S\ref{sec:eval}--\ref{sec:limits}), with
completeness at a fixed purity as the headline metric, a reweighting that undoes our own training-set subsampling,
and stress tests on independent, targeted and out-of-range samples. Fourth, we test transfer to RMDC26, an
independent simulation of the survey made with a different simulator (\S\ref{sec:gulls}); it exposes a failure of
the released model on the survey's observing schedule, which a fine-tune with gap augmentation reduces.

\paragraph{Principal results.} In order of priority, the findings that survive our checks are:
\begin{enumerate}
\item \emph{Complete seasons.} BinML reaches completeness $\bmlCompleteness$ at purity $\bmlPurity$ on detectable
anomalies. It ranks them nearly as well as a truth-informed reference and, on a common test set, well above a fitted
single-lens residual statistic (\S\ref{sec:results}). The purity holds only at the simulated anomaly prevalence, and
both numbers move with the adopted detectability floor (\S\ref{sec:limits}).
\item \emph{Labels.} Trained on generator intent instead of the policy-conditioned labels, the same network loses
$\bmlAbLabelGap$ in macro-F1 against those labels and flags anomalies at a purity of only $\bmlAbLabelGenPur$. Each
version wins only on the labels it was trained on (\S\ref{sec:ablations}).
\item \emph{Observing pauses.} The survey's F146 pauses break the released model, and gap augmentation removes most
of the failure. The collapse reproduces on our own seasons with only the pauses imposed, and the repair is many times
the spread between training seeds (\S\ref{sec:limits}, \S\ref{sec:gulls}).
\item \emph{Streaming.} At the operating threshold, alerts rarely precede the anomaly. Revealed in F146,
$\bmlCascDetFrac\%$ of eligible binaries alert within the season and $\bmlCascPrematurePct\%$ before a truth-informed
onset ($\bmlCascPrematurePersistPct\%$ under a stricter onset). Premature alerts stay rare on RMDC26, although fewer
of its anomalies alert within the season (\S\ref{sec:cascade}, \S\ref{sec:gulls:cascade}).
\item \emph{Operating envelope.} Beyond the natural priors of its training set the released model fails in
identifiable regimes: very wide binaries, variables with season-length periods, sub-day single lenses and faint
sources, the last two by producing false anomalies (\S\ref{sec:limits}).
\end{enumerate}
Two results are conditional. The fine-tuned checkpoint's RMDC26 numbers are optimistic, because RMDC26 guided its
choice, and at a realistic prevalence its streaming alerts need a second stage that removes single-lens contaminants
(\S\ref{sec:gulls}). Four are not established: a causal timing benefit of the truncation augmentation, a lead of the
recommended recipe over the finite-source recipe without the measured pauses, anomaly information carried by the colour bands across simulators, and an
effect of the survey's 12-minute cadence (\S\ref{sec:limits}--\ref{sec:discussion}).

\section{Simulated survey and labelling}\label{sec:sims}

\begin{figure*}[tbp]
\centering
\includegraphics[width=0.98\textwidth]{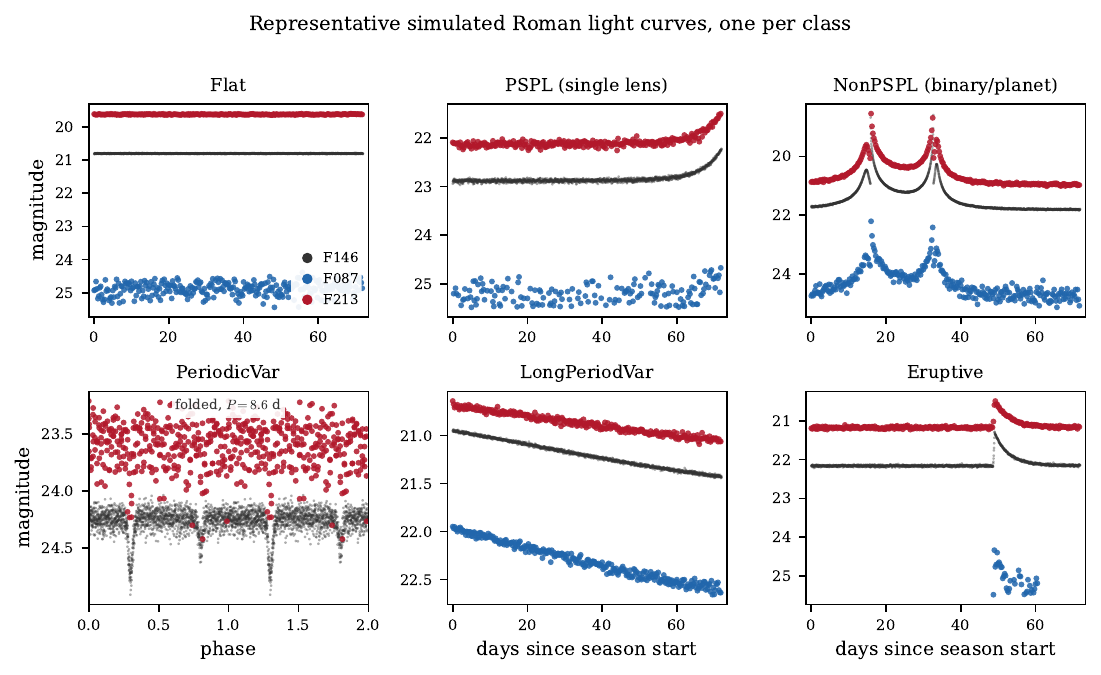}
\caption{Illustrative simulated \Rom{}-like light curves, one per class (F146 in grey, the
bluer F087 in blue, the redder F213 in red), under the simulator assumptions. Only bands with
surviving epochs are plotted (the periodic-variable example has no F087 epochs), and heavy dust leaves F087
undetected for $\bmlNoFilterBlue\%$ of detectable-anomaly events. \texttt{Flat} sources are
noise-dominated; \texttt{PSPL} shows the smooth single-lens magnification; \texttt{NonPSPL}
carries the sharp caustic features that mark a binary or planetary lens. The simulated lens
magnification is intrinsically achromatic, although blending makes the observed amplitudes
band-dependent. The three
variable-star classes span short-period pulsators and eclipsing binaries (\texttt{PeriodicVar},
shown phase-folded), slow red-giant variability (\texttt{LongPeriodVar}), and outbursts
(\texttt{Eruptive}). The visual separability of the caustic signature from ordinary single-lens
curvature is the information the model must preserve. The examples are deliberately selected for
visual legibility and correct model classification rather than sampled at random; they are not
performance evidence. Aggregate results are reported in \S\ref{sec:results}.}
\label{fig:gallery}
\end{figure*}

\subsection{Six classes across three bands}
We simulate \Rom{} GBTDS light curves in the six selected classes of Figure~\ref{fig:gallery}.
\texttt{Flat} sources show no
detectable event. \texttt{PSPL} events are single-lens, point-source point-lens microlensing
\citep{Paczynski1986}. \texttt{NonPSPL} events---the anomalous, science-critical class---are
binary and planetary lenses, computed with the contour-integration code \textsc{VBBinaryLensing}
\citep{Bozza2010,Bozza2018}, and are distinguished by the caustic perturbations visible in the
third panel of Figure~\ref{fig:gallery}. The remaining three classes are the variable-star
populations that dominate the real bulge and are the classifier's most dangerous contaminants:
\texttt{PeriodicVar} (RR~Lyrae, eclipsing binaries, $\delta$~Scuti), \texttt{LongPeriodVar}
(Miras, semiregulars, and OSARGs---small-amplitude red-giant pulsators---whose slow rise most
readily mimics a long-timescale microlensing event), and \texttt{Eruptive} (dwarf novae and Be
outbursts). We adopt an authored truncated log-normal event-timescale distribution whose mean is
anchored to an empirical inner-bulge estimate \citep{Mroz2019}. Binary mass ratio and projected
separation are instead drawn log-uniformly over broad analytic supports; they are not a fitted
population model \citep{Suzuki2016,Zhang2021}. Variable-star periods and amplitudes are motivated
by OGLE bulge catalogues, but the generated curves are phenomenological analytic waveform families
rather than sampled empirical templates \citep{Soszynski2013,Soszynski2014}. Every event is realised
on a hybrid \Rom{}-like schedule: legacy-like $\sim$15-minute wide-band sampling and a single
72-day season, combined with 6-hour visits in each of the current F087 and F213 auxiliary filters.
The curves are degraded by photometric noise, blending, and interstellar extinction. The released
model was trained on this legacy schedule (\S\ref{sec:limits}).

The source population is likewise parametric rather than a Galactic population synthesis. The
observed F146 baseline is uniform from 20 to 25~mag and $A_{K_s}$ is uniform from 0.2 to 1.2,
sampled independently. Baseline colour offsets come from a grey intrinsic source spectrum plus the
adopted extinction law; intrinsic stellar colour and its correlations with luminosity, variability,
and line of sight are not modelled. These choices give a classifier benchmark broad coverage.

Table~\ref{tab:simulation} collects the assumptions most likely to affect transfer.

\begin{table*}[tbp]
\centering
\caption{Core simulation and labelling assumptions for the released model.\label{tab:simulation}}
\small
\hrule
\vspace{4pt}
\begin{minipage}[t]{0.47\textwidth}
\textbf{$t_E$.} Truncated log-normal, median 16.3 d,
$\sigma_{\log_{10}}=0.35$, 1--300 d; authored width, with the mean anchored to
\citet{Mroz2019}.\par\smallskip
\textbf{$u_0$.} $\mathcal{U}(0,2)$; broad analytic support following
\citet{Zhang2021}.\par\smallskip
\textbf{$q$; $s$.} Log-$\mathcal{U}(10^{-6},1)$; log-$\mathcal{U}(0.2,5)$;
benchmark supports, not occurrence rates.\par\smallskip
\textbf{$\rho$; $\alpha$.} Log-$\mathcal{U}(10^{-4},10^{-2})$;
$\mathcal{U}(0,2\pi)$; binary-lens geometry support.\par\smallskip
\textbf{$f_s$.} Log-$\mathcal{U}(0.1,1)$; reference-band source-flux
fraction.\par\smallskip
\textbf{$t_0$.} $\mathcal{U}[-p,72+p]$ d, where
$p=\min(0.5t_E,36\,{\rm d})$; permits partial and out-of-season peaks.
\end{minipage}\hfill
\begin{minipage}[t]{0.47\textwidth}
\textbf{F146 baseline.} $\mathcal{U}(20,25)$ AB mag; observed reference-band
baseline.\par\smallskip
\textbf{$A_{K_s}$; intrinsic SED.} $\mathcal{U}(0.2,1.2)$ mag; grey in AB;
colours arise only from extinction and blending.\par\smallskip
\textbf{Cadence and window.} F146 every 15 min; F087 and F213 every 6 h; one
72 d season; legacy design.\par\smallskip
\textbf{Noise.} Flux-space source-plus-background noise and a 0.001 mag floor,
sampled independently at each epoch.\par\smallskip
\textbf{Label policy.} $\Delta\chi^2_{\rm event}\geq500$,
$\Delta\chi^2_{\rm anom}\geq160$, and amplitude $\geq0.02$ mag; noise-free
statistics and an unvalidated amplitude floor.
\end{minipage}
\vspace{4pt}
\hrule
\vspace{3pt}

\parbox{0.94\textwidth}{\footnotesize \textit{Note.} Log-$\mathcal{U}$ denotes a distribution
uniform in the logarithm. Variable-star mixtures use the phenomenological waveform families
described in the text and released generator; class quotas are deliberately selected for training
and are not a survey event-rate model.}
\end{table*}

The \texttt{NonPSPL} generator contains static binary lenses (2L1S) with finite-source
magnification, but not binary-source (1L2S) events, annual parallax, or lens orbital motion. The
1L2S omission is the most consequential of the three: a binary source produces a bump on an
otherwise single-lens curve that can mimic a binary-lens anomaly, and it is a long-recognised
degeneracy with planetary-mass 2L1S perturbations \citep{Gaudi1998}. It is therefore the dominant
astrophysical false positive that our purity estimate does not contain, and adding it would
lower the reported \texttt{NonPSPL} purity by an amount we have not measured. Annual parallax
and lens orbital motion distort the light-curve shape but do not manufacture a caustic-like
feature, so we expect them to matter less over a single 72-day season. The contaminant set
likewise omits many real irregular and correlated systematics.

\subsection{Labelling by an adopted synthetic detectability policy}\label{sec:detcond}
BinML's policy-conditioned synthetic labels are set by explicit thresholds applied to simulated,
noise-free curves, rather than by generator class alone; we use ``detectability-conditioned'' as
shorthand for this policy. A microlensing event whose in-window amplitude falls below the adopted
floor is labelled \texttt{Flat}. Likewise, a binary whose caustic perturbation falls below the
anomaly thresholds is labelled \texttt{PSPL}. For binaries we measure the departure of the
noiseless curve from a refitted single-lens model and withhold the anomalous label when that
departure is too small under the policy.

The class definitions---and therefore every metric in this paper---depend on these thresholds. An
event must reach $\Delta\chi^{2}_{\mathrm{event}} \ge 500$ against a flat baseline to be a
detected event at all; a binary must reach $\Delta\chi^{2}_{\mathrm{anom}} \ge 160$ against its
best-fitting single-lens model to keep the anomalous label; and both statistics must exceed a peak
amplitude of $0.02$~mag. Both $\Delta\chi^{2}$ values are computed on noise-free curves, so neither
is a likelihood-ratio statistic: under the null each is identically zero, and each grows in
proportion to the epoch count. At \Rom{}'s sampling that makes both $\chi^{2}$ cuts close to
vestigial for our error model and leaves the $0.02$~mag amplitude floor as the operative criterion. That floor is an
adopted simulation policy rather than a measured instrumental limit. Section~\ref{sec:ablations}
measures what the labelling scheme buys against the alternative of labelling by generator intent.

The scale of the relabelling is the point. Across the stored events of the final test set,
$\bmlRelabelled\%$ receive a policy-conditioned label that differs from the class they were generated as. The effect is
concentrated where it should be. Of the stored events generated as binary or planetary lenses, only
$\bmlNonpsplKept\%$ show a detectable anomaly and keep the anomalous label; $\bmlNonpsplToPspl\%$
have a caustic perturbation below those thresholds and are labelled as single lenses. (Those
single-lens by-products are stored only in part, \S\ref{sec:eval}; over all generated binaries the two
fractions are $\bmlNonpsplKeptW\%$ and $\bmlNonpsplToPsplW\%$.) Similarly,
$\bmlLpvToFlat\%$ of the long-period variables vary too weakly within a single season to be
detected and are labelled flat. Training against generator
intent asks the network to assign an anomalous or variable label on about a third of its examples
even though the corresponding signal falls below the adopted policy threshold.

\section{Model}\label{sec:model}

\begin{figure*}[tbp]
\centering
\includegraphics[width=0.92\textwidth]{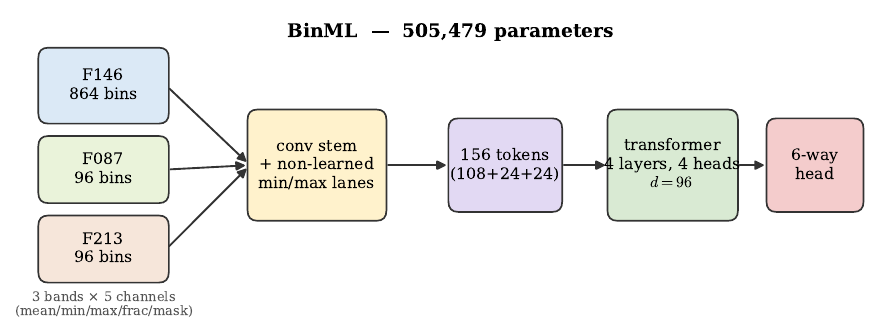}
\caption{BinML architecture. Each of the three \Rom{} bands is binned onto a fixed grid whose
bins carry five channels---baseline-relative mean, min, and max magnitude, observed fraction, and
an observed mask. A convolutional stem, whose non-learned min/max lanes preserve caustic extrema
by construction, reduces the bands to $\bmlNtokens$ tokens that a four-layer transformer
classifies into six classes. The whole model has $\bmlNparams$ parameters.}
\label{fig:schematic}
\end{figure*}

BinML has two parts (Figure~\ref{fig:schematic}). The first is a small convolutional network---a
stack of learned filters that scan along the light curve looking for local shapes, the same kind
of building block used in image recognition. The second is a transformer, a now-standard
architecture that lets every part of the light curve ``attend to'' every other part, so the model
can weigh, for example, a brief brightening against the overall trend around it. Together they
come to just $\bmlNparams$ trainable numbers, which by the standards of modern deep learning is
tiny. The small size is deliberate. We are not short of training data---we simulate millions of events
($\bmlTrainFinalEvents$ million in the final training stage alone)---so the pressure is not to build a larger model but to build one cheap enough to
run on the entire survey, night after night. A compact network that classifies a light curve in a
single pass is far more useful here than a heavy one applied only to a pre-selected handful of
candidates.

The model reads the light curve in a form that keeps the survey's own timing. Each of the three
filters is divided into a fixed set of time bins across the 72-day observing season: the workhorse
F146 filter into $\bmlBinsF$ bins (from $\bmlEpochsF$ individual exposures taken every
$\bmlCadence$~minutes), and the two colour filters into 96 bins each. For every bin the model is
given five simple numbers: the average brightness in that bin, the brightest and faintest points
in it, the fraction of the bin that was actually observed, and a flag saying whether it was
observed at all. All brightnesses are measured relative to a single quiet-state (baseline)
level defined in F146 and subtracted from all three filters. This removes absolute source
brightness while retaining the simulated inter-band offsets, including the effects of extinction
and blending, but not an independently measured intrinsic source colour.

The training and frozen evaluations use the simulator-provided F146 baseline. A deployed pipeline
would estimate that level from a partial, possibly magnified light curve; the released inference
interface includes an estimator, whose error we have not evaluated against the generator value.

Keeping the brightest and faintest point in each bin, rather than only the average, retains narrow
caustic structure during time binning. In the largest measured case, mean pooling
would reduce a nearly three-magnitude excursion to about a third of a magnitude. We therefore
propagate exact extrema through each strided reduction stage before a learned projection combines
the channels; the extrema are not supplied unchanged to the final classifier. When a colour filter
is missing for an event---the
bluer F087 filter yields no usable epoch for $\bmlNoFilterBlue\%$ of detectable-anomaly
events behind heavy dust---the model is simply told to
ignore it rather than being fed a guess, and such anomalies are still recovered at $\bmlSliceNoBlue$ (argmax recall). A final pooling step combines the processed bins into a
single summary, from which a standard classifier reads off the six class probabilities. The model
uses only the binned brightnesses; it does not use the individual error bars.

This compactness makes repeated survey-scale scoring practical. Classification is a single forward
pass with no per-event fitting. On a $\bmlInferCores$-core \bmlInferCpu{} CPU with
$\bmlInferThreads$ threads and otherwise idle, the model scores $\bmlInferEps$ pre-tokenised light curves per second
($\bmlInferMs$~ms per event) in batches of 1024; the rate falls when other work loads the machine.
\code{validation/inference\_benchmark.py} regenerates this together with the processor, thread count, load average
and timing protocol, and replaces the figure of an earlier revision, whose hardware and script were not retained.

\section{Partial-light-curve evaluation}\label{sec:cascade}

\begin{figure*}[tbp]
\centering
\includegraphics[width=0.98\textwidth]{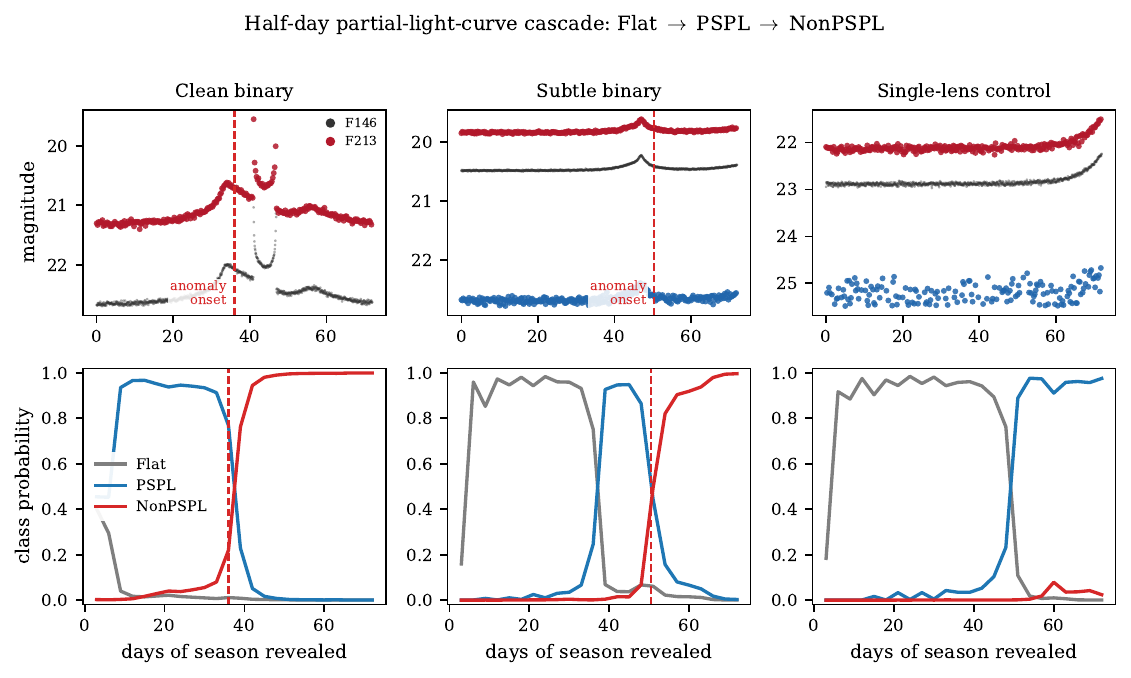}
\caption{The partial-light-curve cascade on three simulated events as the season is revealed. \emph{Top:} the
light curve in the bands with surviving epochs (F146 grey, F087 blue, F213 red); the dashed line marks the anomaly
onset $t_{\mathrm{anom}}$. \emph{Bottom:} BinML's class probability against the days of the season revealed.
The clean binary moves \texttt{Flat}$\rightarrow$\texttt{PSPL}$\rightarrow$\texttt{NonPSPL}, jumping to
\texttt{NonPSPL} near the onset rather than during the smooth rise; the subtle binary follows the same order with a
later, weaker anomaly; the single-lens control acquires no appreciable \texttt{NonPSPL} probability. The three
events are selected illustrations, not evidence; the scan below measures the first \texttt{NonPSPL} threshold crossing,
not the full three-state sequence.}
\label{fig:cascade}
\end{figure*}

A streaming classifier receives a partial light curve. Before its anomaly appears a binary lens is photometrically
a single lens, so assigning the complete-season class to every prefix would teach the network a target the revealed
window does not support. We therefore make the label a function of observation time. For each binary we compute the
day $t_{\mathrm{anom}}$ at which its anomaly first crosses the adopted thresholds, from the noise-free light curve
and a single-lens fit seeded at the injected parameters. During training the network sees light curves truncated at
random days: a binary truncated before $t_{\mathrm{anom}}$ carries the \texttt{PSPL} label, with the detectability
floor re-evaluated on the truncated data, and earns \texttt{NonPSPL} once the anomaly lies inside the revealed
window. The training labels resolve $t_{\mathrm{anom}}$ only to the end of the $7.2$-day interval in which the
anomaly became detectable, a conservative bias that usually delays the label (the evaluation onsets below are
resolved at $0.5$~days). The prefix labels of the other classes are also generator-informed: an eruptive source
changes class at its injected start time, and periodic variability uses an analytic amplitude--period proxy rather
than the realised waveform. Measured against the label rule itself on one training shard, the released training labels differ from it for
$\bmlTruthTruncNonLegacy\%$ of truncated binary presentations, about half of them still \texttt{PSPL} after the
anomaly had become detectable, and for up to $\bmlTruthTruncLpv\%$ of the other classes' presentations (long-period
variables; Table~\ref{tab:labelfid}). The released model is trained with these approximate labels.

\begin{figure*}[tbp]
\centering
\includegraphics[width=0.96\textwidth,height=0.74\textheight,keepaspectratio]{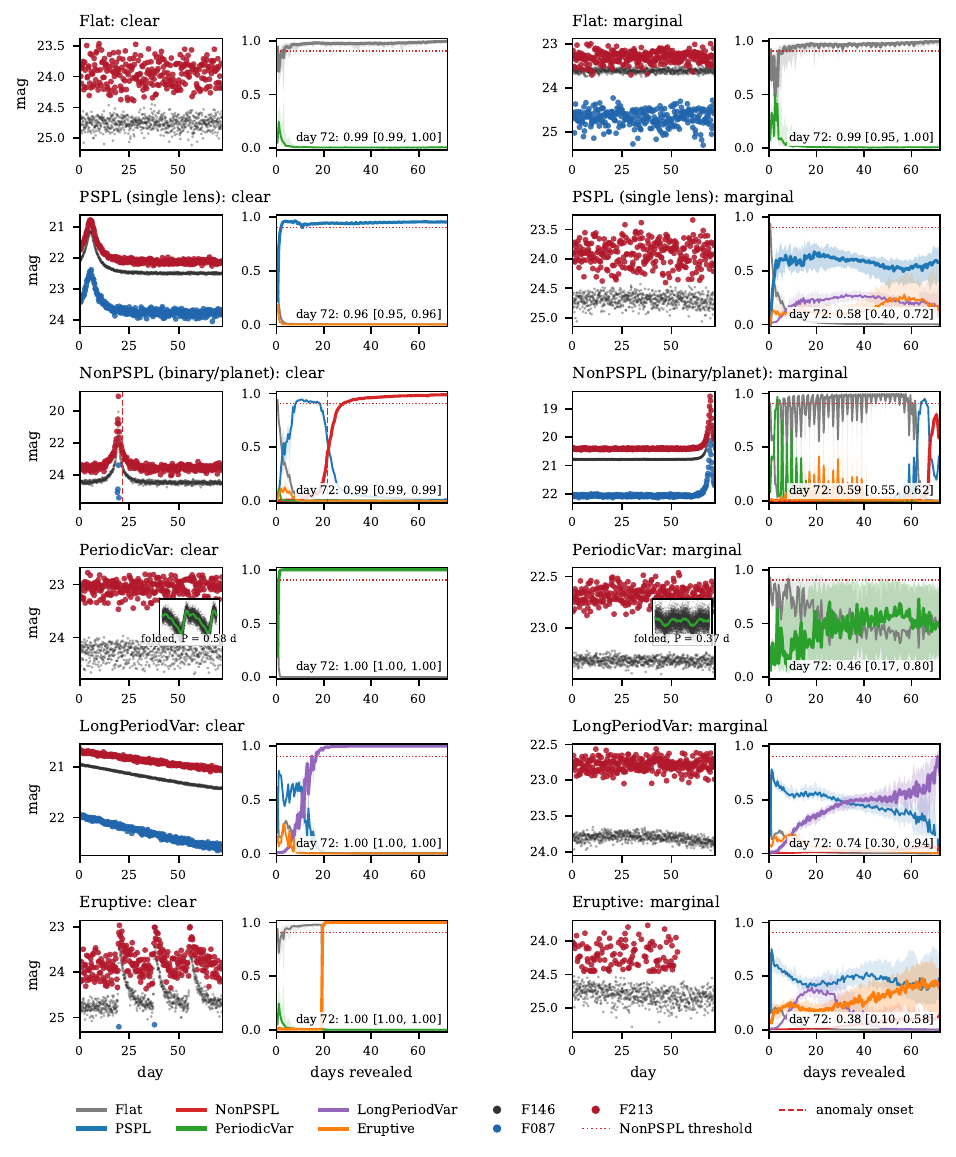}
\caption{Class probability at every half-day cut for one clear and one marginal event per class (released model):
light curve left (insets fold the periodic variables at the true period), class probabilities right. Lines are
medians and bands the 16--84\% range over 30 re-observations of the same event with fresh photometric noise; the
numbers give the event's own-class probability at season end. The clear event is the first of its class in seed
order with a legible signal that is classified correctly on the complete season (for \texttt{PSPL}, peaking inside
the season); the marginal one is, among the first 300 of its class, the one whose end-of-season own-class
probability stays closest to 0.5 over repeated noise draws; for \texttt{Flat} even that event is called with
probability near 1. Dotted: the \texttt{NonPSPL} operating threshold; dashed: the anomaly onset (generator grid). Generated by
\code{paper/make\_data\_figures.py}, which checks these statements on the events it draws.}
\label{fig:probconf}
\end{figure*}

Figure~\ref{fig:cascade} shows the cascade on individual events, and Figure~\ref{fig:probconf} extends it to a clear
and a marginal event of every class, each re-observed 30 times with fresh photometric noise: the clear events settle
once their evidence appears, whereas the marginal ones wander as the season is revealed, and for most of them the
noise draw alone moves the end-of-season call by tens of percentage points; the flat source stays near 1.

\paragraph{Protocol.} An \emph{eligible event} is a simulated binary whose anomaly survives
detectability-conditioned labelling and has a finite onset; eligibility never depends on the model. For each of
$\bmlCascN$ eligible binaries we reveal the season in half-day steps, scoring F146 alone, and record the
\emph{alert}, the first cut at which $P(\texttt{NonPSPL})$ reaches the operating threshold; an event with no alert
is right-censored. An alert is \emph{premature} if it precedes the onset, and the \emph{lag} is alert time minus
onset time. The onset is ambiguous, because the anomaly statistic is not monotone in revealed time: as more of the
season arrives the best single-lens fit can absorb an early deviation, which happens for $\bmlCascNonMonotone$ of
the $\bmlCascN$ events. We therefore bracket it, between the \emph{first-detectable} cut and the cut after which
the anomaly stays detectable to the end of the season (\emph{persistently detectable}), and report both; the
generator's own $7.2$-day grid rounds the onset upward by a median of $\bmlCascOnsetShift$~days and counts on-time
alerts as premature.

\begin{figure}[tbp]
\centering
\includegraphics[width=0.9\columnwidth]{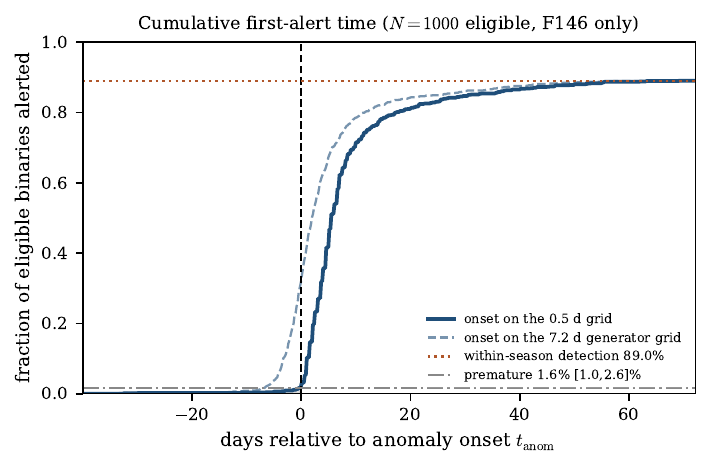}
\caption{Cumulative first-alert time for the $\bmlCascN$ eligible binaries, F146 only, half-day grid. The height at
$t<0$ (shaded) is the premature-alert fraction, the plateau the within-season detection fraction, the shortfall to
1 the right-censored events. Solid: alerts scored against the half-day onset; dashed: against the generator's coarse
$7.2$-day onset, which inflates the premature fraction. From \code{validation/cascade\_trace.npz}.}
\label{fig:cascade_summary}
\end{figure}

\paragraph{Results.} BinML alerts on $\bmlCascDetFrac\%$ of eligible binaries within the season. The alert precedes
the onset for $\bmlCascPrematurePct\%$ of eligible events (95\% CI $[\bmlCascPrematureLo,\bmlCascPrematureHi]\%$)
under the first-detectable onset and for $\bmlCascPrematurePersistPct\%$ under the persistent one, and the other
alerts come a median of $\bmlCascMedianLagNonPrem$ or $\bmlCascMedianLagPersist$~days after it
(Figure~\ref{fig:cascade_summary}). The timing depends strongly on the alert policy (Table~\ref{tab:policy}, Appendix~\ref{app:robust}).
Coarser update grids, consecutive crossings and all three bands each lower the premature rate further and delay the
alerts, and consecutive crossings also cost detection. Alerting on the argmax class instead of the threshold makes
detection near-complete but premature for $\bmlCascArgmaxPct\%$ of eligible binaries. Whether the truncation
augmentation \emph{causes} the intended ordering is tested in \S\ref{sec:ablations}.

\paragraph{Every class in the stream.} The scan above says nothing about how many alerts a stream would raise, so we
also revealed every event of the two held-out shards of \S\ref{sec:limits} ($\bmlRefStreamN$ events of all six
classes, partly overlapping the rows on which the threshold was chosen) in the same half-day steps
(Table~\ref{tab:stream}). With all three bands no flat source or synthetic variable alerted, and the stream raised
$\bmlRefStreamAlertsDay$ alerts per 1,000 events per day, $\bmlRefStreamPurity\%$ of them from detectable anomalies at
the simulated $\bmlRefStreamPrev\%$ prevalence. Nearly all false alerts came from binaries whose anomaly falls below
the detectability policy. With F146 alone the purity is $\bmlRefStreamFPurity\%$, and at lower prevalence it falls by
the prior-shift arithmetic of Figure~\ref{fig:prior}.

\section{Evaluation methodology}\label{sec:eval}

Three choices define what the synthetic benchmark measures.

The first is how we summarise performance. A single accuracy figure is misleading here, because
the anomalous events are so rare that a model could score well simply by never flagging one. What
a follow-up team actually needs to know is a pair of numbers. One is \emph{purity}: of the events
the model flags as anomalous, what fraction really are. The other is \emph{completeness}: of the
anomalous events that exist, what fraction the model catches. These are precisely the quantities
tabulated as precision and recall in Table~\ref{tab:perclass}, and their harmonic mean is the F1
score there (macro-F1 being its unweighted average over the six classes). These trade off against each
other---flag more events and you catch more real ones but also let in more false ones---so we fix
the purity to a chosen value, $\bmlPurityTarget$, and report the completeness reached at that
setting as our headline number. This is exactly the form in which a survey team would state a
requirement: ``keep the flagged anomaly sample at least ninety per cent pure, and report how many
detectable anomalies remain.'' This is not the same as planet completeness because
\texttt{NonPSPL} also contains stellar binaries.

The second is a partial correction for how the training set was built. To train efficiently we
subsample the abundant demoted-binary by-products, and each test event carries a weight that
reverses \emph{that} subsampling, applied to purity (which depends on the mix of false positives)
but not to completeness (a per-class property). The weighting undoes one internal sampling step; it
does \emph{not} reweight the deliberately chosen generator class quotas to a survey event-rate
prior.

The third is a reference to judge the anomaly ranking against. For each event we can compute, from
the noiseless light curve and the true parameters, its injected anomaly \dchisq{}---in effect how
detectable the anomaly would be to an observer who already knew the answer. This is a
\emph{truth-informed reference}, not an oracle upper bound: it uses information the survey never
has, and a learned model exploiting other morphology could in principle rank better on real, noisy
data. Comparing BinML against it measures how much of the injected
anomaly ordering the model reconstructs from the raw measurements alone.

\section{Results}\label{sec:results}

\begin{figure}[tbp]
\centering
\includegraphics[width=0.95\columnwidth]{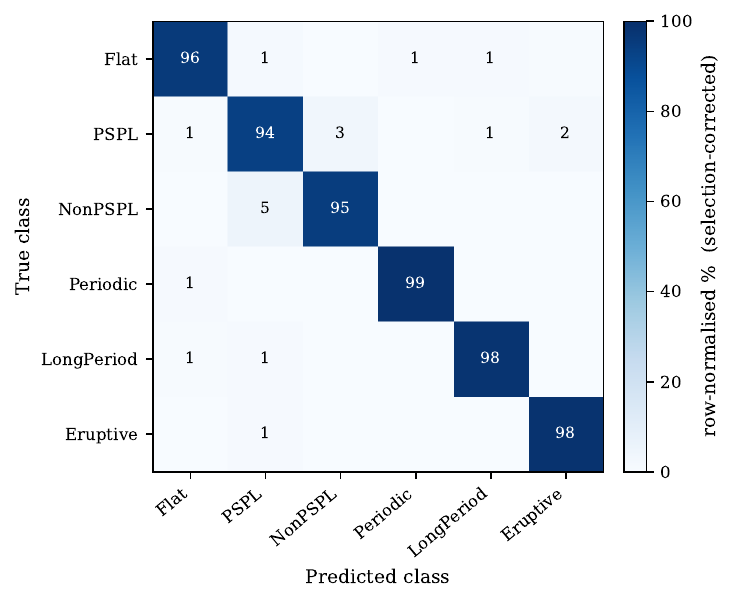}
\caption{Row-normalised, selection-corrected confusion matrix. The largest off-diagonal,
\texttt{NonPSPL}$\rightarrow$\texttt{PSPL} ($\bmlConfNpToPspl\%$), is genuine recovery loss, mostly on wide
binaries; the smaller \texttt{PSPL}$\rightarrow$\texttt{NonPSPL} term ($\bmlConfPsplToNp\%$) is what depresses
\texttt{NonPSPL} precision.}
\label{fig:confusion}
\end{figure}

We evaluate complete 72-day curves from a held-out pool of $\bmlNpool$ events, split once into a $\bmlNval$-event
validation set, on which the operating threshold is fixed, and a disjoint $\bmlNtest$-event final-test set on
which the results below are computed. On it BinML reaches a completeness of $\bmlCompleteness$ (event-bootstrap
95\% CI $[\bmlCompletenessLo,\bmlCompletenessHi]$) at the fixed anomaly purity of $\bmlPurity$, and an anomaly
average precision of $\bmlAP$. Per-class performance is in Table~\ref{tab:perclass} and the confusion structure in
Figure~\ref{fig:confusion}. The interval covers test-event sampling only, not training-seed or
threshold-calibration uncertainty.

\begin{deluxetable}{lcccc}
\tablecaption{Per-class performance on the independent $\bmlNtest$-event test set. Each event is assigned to the
class with the largest predicted probability (argmax), so these are multi-class figures rather than the
anomaly-detection operating point. Precision, recall and F1 are weighted by $1/\mathrm{keep\_prob}$ to undo the
generation-time subsampling; support is the unweighted number of stored test events with each label.
\label{tab:perclass}}
\tablehead{\colhead{Class} & \colhead{Support} & \colhead{Recall} & \colhead{Precision} & \colhead{F1}}
\startdata
Flat          & \bmlSupFlat          & \bmlFlatR          & \bmlFlatP          & \bmlFlatF \\
PSPL          & \bmlSupPSPL          & \bmlPSPLR          & \bmlPSPLP          & \bmlPSPLF \\
NonPSPL       & \bmlSupNonPSPL       & \bmlNonPSPLR       & \bmlNonPSPLP       & \bmlNonPSPLF \\
PeriodicVar   & \bmlSupPeriodicVar   & \bmlPeriodicVarR   & \bmlPeriodicVarP   & \bmlPeriodicVarF \\
LongPeriodVar & \bmlSupLongPeriodVar & \bmlLongPeriodVarR & \bmlLongPeriodVarP & \bmlLongPeriodVarF \\
Eruptive      & \bmlSupEruptive      & \bmlEruptiveR      & \bmlEruptiveP      & \bmlEruptiveF \\
\hline
\multicolumn{4}{l}{Macro-F1} & \bmlMacroF \\
\enddata
\tablecomments{Of the \texttt{NonPSPL} false positives, $\bmlFpDemotedPct\%$ are events \emph{generated} as
binaries whose anomaly falls below the detectability floor and were therefore labelled \texttt{PSPL}
(\S\ref{sec:detcond}). They remain false positives under the adopted policy; the model's flagging them suggests it responds to
sub-threshold anomaly signal (or to correlated source properties); whether that sensitivity is real needs independent
detection statistics.}
\end{deluxetable}

\begin{figure}[tbp]
\centering
\includegraphics[width=0.85\columnwidth]{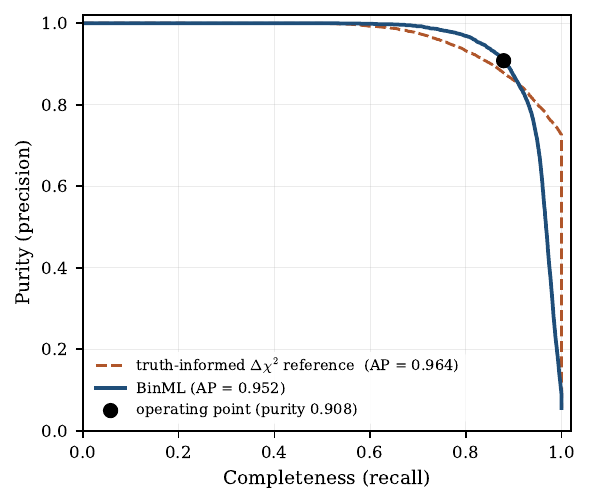}
\caption{Anomaly (\texttt{NonPSPL}) precision--recall. BinML (solid) tracks the truth-informed \dchisq{}
reference (dashed), computed from the noiseless truth and not fieldable. The marker is the fixed-purity operating
point of the headline number.}
\label{fig:pr}
\end{figure}

The largest off-diagonal term, \texttt{NonPSPL}$\rightarrow$\texttt{PSPL} at $\bmlConfNpToPspl\%$ of the true anomaly
row, is genuine loss of detectable anomalies, with two sources. Most of these misses ($\bmlNpToPsplWidePct\%$) are
wide binaries, almost all with $q \ge 0.1$: the top bin of the separation prior ($s > \bmlSTopBin$) holds only
$\bmlDetWidePct\%$ of the detectable anomalies, but its binaries are missed $\bmlWideMissLo$--$\bmlWideMissHi\%$ of
the time at every evidence strength up to $\Delta\chi^2 = 10^6$. The remaining misses concentrate at weak anomalies.
The reverse confusion, \texttt{PSPL}$\rightarrow$\texttt{NonPSPL} ($\bmlConfPsplToNp\%$), is what depresses
\texttt{NonPSPL} precision, and $\bmlPsplToNpDemotedPct\%$ of it is demoted binaries. The most dangerous physical
confusion, a \texttt{LongPeriodVar} read as microlensing, occurs at only $\bmlLPVtoPSPL$. The operating threshold is a
free parameter, so a follow-up programme can set the balance between the two error types anywhere along
Figure~\ref{fig:pr}.

\begin{figure*}[t]
\centering
\includegraphics[width=0.88\textwidth]{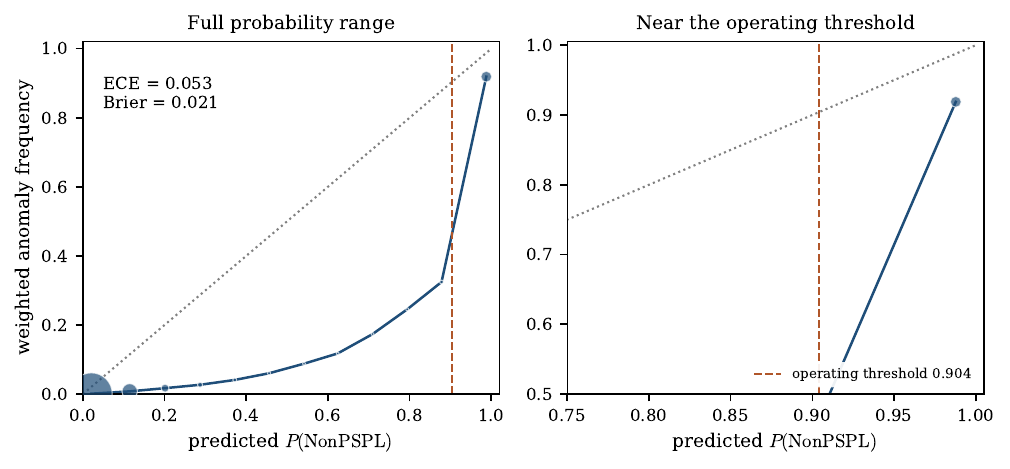}
\caption{One-vs-rest reliability of $P(\texttt{NonPSPL})$ on the frozen test (population-weighted); marker area
is bin occupancy. Expected calibration error $\bmlECE$, Brier score $\bmlBrier$. $\bmlCalibLowWeightPct\%$ of the weight
lies below a score of 0.1, and scores of 0.1--0.9 contribute $\bmlCalibEceMidPct\%$ of the error: those events are
anomalies $\bmlCalibMidFreq$ of the time at a mean score of $\bmlCalibMidScore$ (weighted; $\bmlCalibMidFreqStored$ at
$\bmlCalibMidScoreStored$ among the stored events, so the weighting widens the gap). The right panel enlarges the
region around the fixed operating threshold.}
\label{fig:calibration}
\end{figure*}

Because triage uses $P(\texttt{NonPSPL})$ directly, calibration is evaluated for that one-vs-rest probability: the
population-weighted expected calibration error is $\bmlECE$ and the Brier score $\bmlBrier$
(Figure~\ref{fig:calibration}), with no post-hoc scaling. The error is small because most of the weight sits at low
scores. Most of the error comes from intermediate scores, where the model is over-confident. Above 0.9, where the threshold
sits, the weighted anomaly frequency is $\bmlCalibTopFreq$ at a mean score of $\bmlCalibTopScore$.

Figure~\ref{fig:pr} compares the anomaly ranking with the truth-informed reference of \S\ref{sec:eval}: average
precision $\bmlAPnet$ against the reference's $\bmlAPoracle$. The reference ranks by the same \dchisq{} that
defines the label, so the gap measures how faithfully BinML reconstructs the label-defining quantity from noisy
photometry in a single pass, without fitting a binary-lens model. Argmax recall rises from $\bmlSliceSuzuki$ near
the planet-like mass-ratio break to $\bmlSliceStrongAnom$ for the strongest anomalies.

\begin{figure*}[tbp]
\centering
\includegraphics[width=0.95\textwidth]{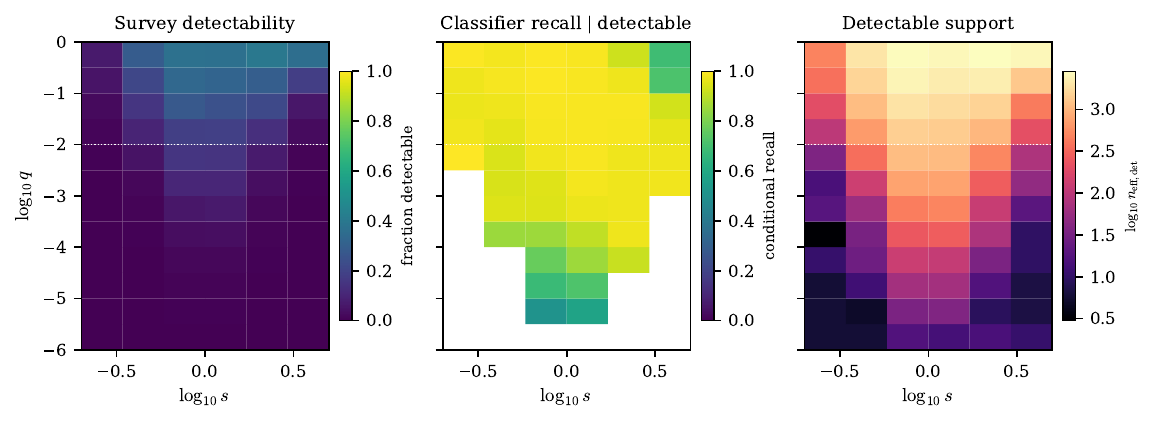}
\caption{Recovery across the $(\log s,\log q)$ plane on the frozen final-test split. \emph{Left:} survey
detectability, the weighted fraction of generated binaries whose anomaly clears the detectability floor.
\emph{Centre:} the classifier's conditional recall given a detectable anomaly. \emph{Right:} $\log_{10}$ of the
effective detectable-event count per cell. Cells with fewer than 30 effective events (left) or effective
detectable events (centre) are blank. The dotted line marks $q=10^{-2}$. Conditional recall has a median of
$\bmlEffMedian$ over populated cells, falling to $\bmlEffMin$--$\bmlEffLowqHi$ in the thinly populated cells at
$\log q < -4$ and to $\bmlEffWideBigqLo$--$\bmlEffWideBigqHi$ in the two well-populated widest-separation cells at
$q > 0.1$.}
\label{fig:plane}
\end{figure*}

\begin{figure}[tbp]
\centering
\includegraphics[width=0.98\columnwidth]{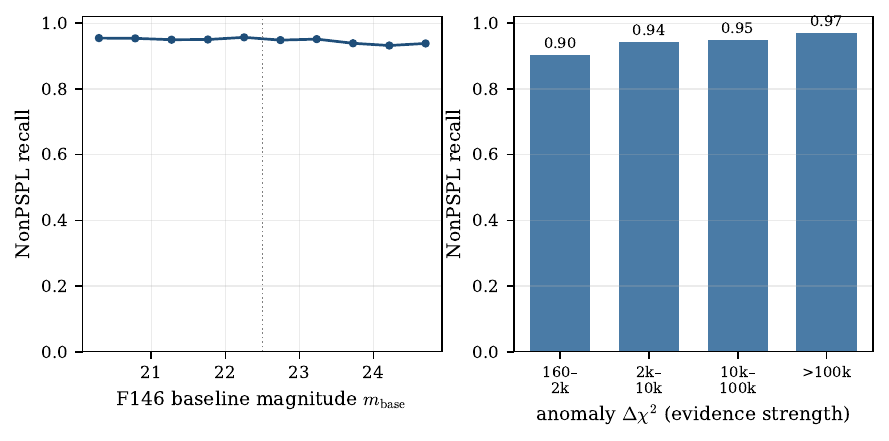}
\caption{\texttt{NonPSPL} recall versus source baseline magnitude (left) and injected anomaly \dchisq{} (right).
The dotted line at $m_{\rm base}=22.5$ marks the faint-source boundary used in the text.}
\label{fig:params}
\end{figure}

The \texttt{NonPSPL} class spans six decades in mass ratio $q$, and Table~\ref{tab:massratio} splits completeness by
regime: it is $\bmlQStellarComp$ for the stellar-binary-like ratios above $10^{-2}$ that dominate the aggregate and
falls to $\bmlQLowmassComp$ below $10^{-4}$. These are ratios, not companion masses. Across the $(\log s,\log q)$
plane (Figure~\ref{fig:plane}), in the spirit of ground-survey detection-efficiency maps \citep{Tsapras2016}, recall
conditional on a detectable anomaly has a median of $\bmlEffMedian$ over populated cells and is lowest in the thinly
populated cells at $\log q < -4$ and the widest-separation cells at $q > 0.1$. The steep fall of detectability toward
small $q$ is a property of the simulated survey, not of the classifier: where they are detectable, events with
$q<10^{-3}$ are recovered at $\bmlSliceDeepPlanet$ (argmax). Recall is only slightly lower toward faint baselines and
weak anomalies (Figure~\ref{fig:params}), and remains $\bmlSliceFaint$ (argmax) for $m_{\mathrm{base}}>22.5$.

\begin{deluxetable}{lrc}
\tablecaption{Completeness at the fixed operating threshold by lens mass ratio $q$, on the frozen test set. Counts
are anomalies retained by the adopted detectability policy.\label{tab:massratio}}
\tablehead{\colhead{Regime} & \colhead{$N$} & \colhead{Completeness}}
\startdata
Stellar-binary-like, $q>10^{-2}$         & \bmlQStellarN & \bmlQStellarComp \\
High planet-like ratio, $10^{-3}<q<10^{-2}$ & \bmlQGiantN   & \bmlQGiantComp \\
Intermediate ratio, $10^{-4}<q<10^{-3}$  & \bmlQNeptuneN & \bmlQNeptuneComp \\
Low ratio, $q<10^{-4}$                    & \bmlQLowmassN & \bmlQLowmassComp \\
\enddata
\end{deluxetable}

Three noisy-photometry baselines on a common set of $\bmlBaseNtest$ freshly simulated events
(Table~\ref{tab:baselines}) place the network against fieldable alternatives: a fitted single-lens residual statistic
(a \dchisq{}-style score from a Paczynski fit to the noisy F146 curve) and gradient-boosted-tree and logistic
classifiers \citep{scikit-learn} on hand-built morphological features. Every method sees the same events in the same
single band at full cadence, but the training budgets are unmatched. BinML's average precision is $\bmlBaseBinml$,
against $\bmlBasePspl$ for the fitted residual, the best of the three baselines.

\begin{deluxetable}{lc}
\tablecaption{Anomaly-detection average precision for BinML and noisy-photometry baselines on a common
$\bmlBaseNtest$-event test set.\label{tab:baselines}}
\tablehead{\colhead{Method} & \colhead{Average precision}}
\startdata
BinML (this work)                       & \bmlBaseBinml \\
Gradient-boosted trees (features)       & \bmlBaseGbt \\
Logistic regression (features)          & \bmlBaseLogistic \\
Fitted single-lens residual ($\dchisq$) & \bmlBasePspl \\
\enddata
\tablecomments{All methods see the same events and the same single band (F146) at full cadence; the feature
classifiers are trained on a disjoint split of the same set. Half of the set's events are generated as binaries,
nothing is subsampled, and $\bmlBasePrev\%$ carry the anomaly label. BinML was pretrained on a much larger simulation set,
so this is not a controlled method comparison. Generated by \code{validation/baselines.py}.}
\end{deluxetable}

\section{Generalisation and limits}\label{sec:limits}

\paragraph{Stress tests.} Held-out numbers can reflect memorised training examples, so we also score a
$\bmlStressN$-million-event stress set drawn from a disjoint pseudo-random stream: a natural-population subset,
targeted regimes and out-of-range sweeps that push one parameter beyond the natural priors. The set was scored with
the released model's predecessor; for the released model we regenerated and scored a subset (Table~\ref{tab:stress}).
On the
natural population the released model reproduces its held-out performance (macro-F1 $\bmlStressRelMacroF$ against
$\bmlMacroF$). Its training was not blind to the regimes tested below (Table~\ref{tab:stress}), so for it these numbers
measure how far that coverage carries.

The out-of-range sweeps expose four failures. Anomaly recall falls to $\bmlStressRelWidesep$ for very wide
separations ($s = 5$--$12$), and periodic variables with periods comparable to or longer than the season are
recovered only $\bmlStressRelLongp$ of the time, since within one window they are not observably periodic. Two
failures manufacture spurious anomalies, the mode that matters most for follow-up: $\bmlStressRelShortteSingleNp\%$ of
detectable sub-day single lenses are called anomalies, and among faint microlensing events ($m = 25$--$27.5$) without a
detectable anomaly the false-anomaly rate rises from $\bmlStressRelNatMlFa\%$ to $\bmlStressRelFaintMlFa\%$. Anomaly
precision on the faint events collapses, mostly because of the faint photometry rather than the sweep's class mix.
Each failure has a plausible physical cause (too few epochs on the peak, a signal that does not complete within the
window, noise comparable to the signal); they are the current model's operating envelope, not established limits of
the method.

\paragraph{Cadence.} BinML is a specialist for dense, nearly continuous space-based sampling; archival ground-survey
light curves are outside the evaluated regime. A matched-density test isolates the gap topology of a ground network
such as KMTNet \citep{Kim2016}: at the same visit counts, anomaly recall through an eight-hour nightly window is zero
where uniform sampling still recovers part of it, and a gap-free regular grid keeps working where random uniform
sampling fails (Table~\ref{tab:density}). Empty two-hour bins are therefore what makes the released model fail
outright, although thinning alone also costs recall and the arrangement of the visits matters beyond empty bins. Our
schedule is a legacy \Rom{}-like design; the current survey specifies F146 every 12 minutes, staggered colour visits, 66-second exposures and six high-cadence
plus four low-cadence seasons \citep{STScI2025GBTDS,ROTAC2025}. Retraining the whole pipeline at the 12-minute rate
makes no difference we can resolve with one seed per arm (Table~\ref{tab:robust}). The exposure time is not tested,
and the multi-season structure cannot be represented by a single-season input.

\paragraph{The schedule is what the released model cannot survive.} The survey as simulated in RMDC26
\citep{RGESPIT2026} pauses F146 for $\bmlGullsPauseHoursLo$--$\bmlGullsPauseHoursHi$~h per $\bmlGullsSeasonDays$-day
season, in six or seven pauses whose phases differ between seasons. Essentially none of our training events contains
an empty mid-season F146 bin. Imposing the measured pauses on our own held-out seasons, with nothing else changed,
collapses the released model (Table~\ref{tab:gap}): single-lens recall falls from $\bmlGapShippedPsplClean$ to
$\bmlGapShippedPsplSched$, mostly to \texttt{NonPSPL}, and \texttt{Flat} recall from $\bmlGapShippedFlatClean$ to
$\bmlGapShippedFlatSched$. The remedy is an augmentation that blanks random runs of 1--12~h during a 12-epoch
warm-start fine-tune. It raises held-out average precision under the pauses from $\bmlGapApShipped$ to
$\bmlGapApRandNorelabel$ at a small clean-data cost, and training on RMDC26's measured seasons instead gives
$\bmlGapApSeasons$. On our seasons the two are within the spread of three training seeds ($\bmlSeedHeldApRange$); on
RMDC26 the measured pauses lead in recall (\S\ref{sec:gulls}). The released checkpoint's input contract is therefore
\emph{continuous F146}; for a gapped schedule use the recommended checkpoint of \S\ref{sec:gulls}.

\begin{deluxetable*}{lcccccc}
\tablecaption{Our own held-out seasons ($\bmlGapHeldN$ scored events) with the measured RMDC26 pauses imposed
(event $i$ receives the empty bins of high-cadence season $i \bmod 6$); ``clean'' is the same set without pauses.
Rows other than the shipped reference and g08e12 are 12-epoch warm-start fine-tunes of the shipped weights on one
natural-prior pool; one seed each. Generated from \code{validation/gulls/schedule\_finetune.json}.\label{tab:gap}}
\tablehead{\colhead{augmentation} & \colhead{AP clean} & \colhead{AP pauses} & \colhead{PSPL\tablenotemark{a}} &
           \colhead{Flat} & \colhead{NonPSPL} & \colhead{macro-F1}}
\startdata
\input{outputs/gulls_gap_table.tex}
\enddata
\tablenotetext{a}{PSPL, Flat and NonPSPL are argmax recalls under the pauses. The first-season arm trained on one
season's pauses and matches one RMDC26 season in six.}
\tablecomments{``Relabel'' is the caustic-in-gap rule, which labels a binary \texttt{PSPL} when the bins around its
onset are blanked; its label fidelity is in Table~\ref{tab:labelfid}. The text quotes the random-gap arm with the
relabel off, trained like the measured-season arm. A single gap of 1--2~h at mid-season already lowers the shipped
model's single-lens recall from $\bmlGapSensNone$ to $\bmlGapSensTwo$.}
\end{deluxetable*}

\begin{figure*}[tbp]
\centering
\includegraphics[width=0.86\textwidth]{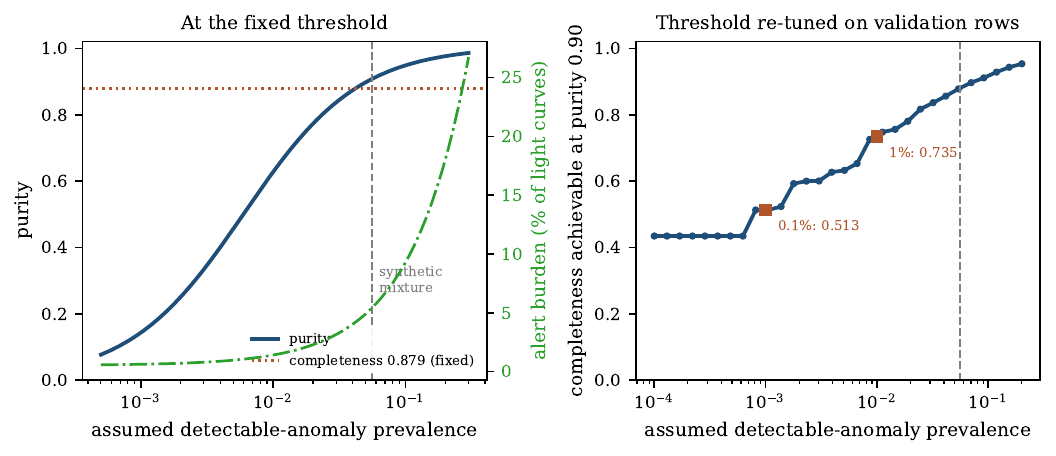}
\caption{Prior sensitivity of the operating point. At the fixed threshold, completeness (dotted) is independent of
anomaly prevalence, but purity (solid) and the alert burden (dash-dot, right axis) are not. The right panel shows
held-out completeness when the threshold is re-selected on the validation split for each assumed prevalence at
purity $\bmlPrevPurTarget$. The dashed line marks our mixture's $\bmlPriorPiZero\%$ prevalence.}
\label{fig:prior}
\end{figure*}

\paragraph{Prevalence.} Purity depends on the prevalence of anomalies in the input stream, which our mixture sets at
$\bmlPriorPiZero\%$ and a real survey stream sets far lower. Under a pure prior shift, completeness at the fixed
threshold stays at $\bmlCompleteness$ while purity falls to $\bmlPurityOnePct$ at 1\% prevalence and
$\bmlPurityTenthPct$ at 0.1\% (Figure~\ref{fig:prior}); re-tuning the threshold to hold the purity costs completeness
instead (Table~\ref{tab:robust}). A deployment should plan against the curve for its own prevalence; this transfer
assumes events that look like ours in different proportions, not a different survey.

\paragraph{Colour calibration and the detectability floor.} An audit against the current Roman tables
\citep{RomanTechInfo} finds our F087 and F213 zeropoints optimistic by $0.10$--$0.14$~mag, the F087 saturation limit
too faint and the thermal backgrounds not reproduced.
Regenerating two held-out shards with the audited colour bands and scoring them with the released model barely moves
the anomaly channel, while the variable classes lose precision, not recall (Table~\ref{tab:robust}). Short fine-tunes
show that the flat-versus-periodic boundary follows the calibration a model is trained on, by an amount that depends
on where training stops, while the anomaly channel does not.
The class boundaries also depend on the $0.02$~mag detectability floor, a stand-in for correlated photometric
systematics. Regenerated with the floor at $0.01$ or $0.05$~mag and scored at the frozen threshold, the same shards
leave the anomaly ranking largely intact but move the operating point: a lower floor raises the anomaly prevalence and the purity
and lowers the completeness, and a higher floor does the reverse. The completeness and purity we quote are conditional
on the $0.02$~mag floor; a survey requirement should rest on a model retrained at the floor its photometry supports.

\section{Cross-simulator validation on an independent \Rom{} simulation}\label{sec:gulls}

Every number so far comes from our own simulator. RMDC26 \citep{RGESPIT2026} simulates the survey with GULLS
\citep{Penny2013,Penny2019} and the SynthPop Galactic model \citep{Kluter2025}, with its own schedule, photometry and
population. No RMDC26 event entered training and no deployed threshold was chosen on it, but it was used to diagnose
the residual false alarms, to set the upper end of the single-lens source-size prior and to choose among
$\bmlGullsNcheckpoints$ fine-tuned checkpoints, so the recommended checkpoint's numbers are the best of several on this
set and are optimistic. Table~\ref{tab:rmdcchecks} collects the second-order checks of this section.

\subsection{Data, selection, and input contract}

RMDC26 contains $\bmlGullsNcatSingle$ single lenses (1S1L), $\bmlGullsNcatPlanet$ planetary lenses (1S2L) and
$\bmlGullsNcatPlanetBin$ planetary lenses with a second source (2S2L), the planetary classes pre-selected by GULLS' own
detection statistic. Two differences limit what it can test. It has no pure binary-source class, so the
\citet{Gaudi1998} degeneracy remains untested, and the source is flagged binary in $\bmlGullsBinSrcPct\%$ of scored
2S2L events, so a \texttt{NonPSPL} call on one of them may respond to its second source rather than its planet. And
its anomalies are planetary (median mass ratio $\bmlGullsQmedPlanet$), whereas $\bmlDetStellarPct\%$ of our
detectable anomalies are stellar-mass-ratio binaries, so transfer recall is not comparable to the completeness of
\S\ref{sec:results}.

Selection uses catalogue parameters only and is applied identically to the three classes: a host single-lens peak
amplitude of at least $0.1$~mag and $1 \le t_{\rm E} \le 300$~d, our natural prior's support. Of the
$\bmlGullsEligibleN$ events that pass, the $\bmlGullsN$ that peak inside one of the six high-cadence seasons are
scored ($\bmlGullsNSingle$ 1S1L, $\bmlGullsNPlanet$ 1S2L, $\bmlGullsNPlanetBin$ 2S2L); $\bmlGullsBetweenPct\%$ peak
between seasons (\S\ref{sec:gulls:seasons}) and most of the rest in low-cadence seasons, outside our support. The host
amplitude cut favours resonant and central-caustic planetary geometries. Some inputs lie outside our training priors, notably brighter baselines, lower blend fractions and much
shorter single lenses. The model sees the 72-day window from the season boundary in all three bands, pooled to 15-minute
epochs as in training, with the baseline taken as the median F146 magnitude far from the catalogue peak; a real-time
pipeline would know neither the boundary nor the peak.

\subsection{Results}\label{sec:gulls:results}

Table~\ref{tab:gulls} compares checkpoints on identical events by two measures: the single-lens false-alarm rate at
the frozen threshold, and planetary recall at matched single-lens false-alarm budgets, which a threshold shift cannot
fake. Rates are per simulated event unless weighted by RMDC26's event rate, which matters because the
unweighted sample over-represents short single lenses, whose false-alarm rate is lower. Event-bootstrap intervals do
not cover training variation, so we read a difference between single runs as unresolved when it is smaller than the
spread of three training seeds of the recommended recipe (Table~\ref{tab:seeds}). The checkpoints form a ladder:
\begin{enumerate}
\item The shipped checkpoint flags $\bmlGullsFaShipped\%$ of single lenses, its first choice split between
\texttt{NonPSPL} and \texttt{PeriodicVar}, the signature of the empty mid-season bins (\S\ref{sec:limits}).
\item Gap augmentation brings the rate to $\bmlGullsFaGapaware\%$. Its residual false alarms rise steeply with
$\rho/|u_0|$, the ratio of source radius to impact parameter (Table~\ref{tab:rho}); these are high-magnification
events, and the likely cause is that our generator's single lenses were point sources.
\item Twelve further epochs with finite-source single lenses \citep{Bozza2018} lower the rate to $\bmlGullsFaFspl\%$
and raise planetary recall at the $\bmlGullsBudgetMid\%$ budget from $\bmlGullsRecGapaware$ to $\bmlGullsRecFspl$. A
control with the same pool, recipe and epochs but point-source single lenses shows that the extra training carries
most of the false-alarm gain and the low-budget recall gain. The physics adds the recall gain at high budgets and
fewer false alarms in the two largest $\rho/|u_0|$ bins, per simulated event only. Even so, false alarms in the
largest-ratio bin stay near $\bmlGullsRhoHiFspl$, so the missing physics explains only part of the residual.
\item On one pool, training on the measured pauses instead of random gaps raises recall at the budget in both
weightings, leading in $\bmlGullsSeasonWins$ of the $\bmlGullsNseasons$ seasons, and lowers false alarms per
simulated event only.
\end{enumerate}
The recommended checkpoint, marked (rec.) in Table~\ref{tab:gulls}, combines steps 3 and 4. Its three seeds flag
$\bmlSeedFaLo$--$\bmlSeedFaHi\%$ of single lenses and reach planetary recall $\bmlSeedRecLo$--$\bmlSeedRecHi$ at the
$\bmlGullsBudgetMid\%$ budget, against $\bmlGullsRecShipped$ for the shipped checkpoint. The two seeds trained after
the choice trail the finite-source checkpoint per simulated event and tie it weighted, so RMDC26 does not separate the
two recipes. At a threshold set to 90\% purity on our own seasons with the pauses imposed, without reading RMDC26, the
recommended checkpoint flags $\bmlSidecarFa\%$ of RMDC26 single lenses ($\bmlSidecarFaW\%$ weighted) with planetary
recall $\bmlSidecarRecPlanet$ / $\bmlSidecarRecPlanetBin$ (1S2L / 2S2L).

\begin{deluxetable*}{lcccccc}
\tablecaption{Cross-simulator transfer on $\bmlGullsN$ RMDC26 events ($\bmlGullsNSingle$ 1S1L, $\bmlGullsNPlanet$
1S2L, $\bmlGullsNPlanetBin$ 2S2L), identical inputs for every row. FA: percentage of single lenses over the frozen
threshold $\bmlThreshold$. R$_x$: 1S2L recall at the threshold that yields a single-lens false-alarm rate of $x\%$
on this population (the $\bmlGullsBudgetMid\%$ and $\bmlGullsBudgetHi\%$ budgets are close to the frozen-threshold
rates of the first finite-source round, $\bmlGullsFaFsplOne\%$, and of gap augmentation, $\bmlGullsFaGapaware\%$,
chosen after seeing the results). Columns marked (w) weight each event by its RMDC26 event
rate (effective sample sizes $\bmlGullsNeffSingle$ single lenses, $\bmlGullsNeffPlanet$ 1S2L). Rows below gap
augmentation add 12 epochs from it with point-source single lenses (control), finite-source single lenses, and
finite sources plus the measured pauses (recommended); the last two rows repeat the recommended recipe with two
other seeds, trained after the choice. One seed each otherwise. The rows up to the finite-source one were trained
with the approximate caustic-in-gap relabel on (Table~\ref{tab:gap}); the last three have it off. The false-alarm rate by source size and the
seed spread are in Appendix~\ref{app:rmdc26}. Generated from
\code{validation/gulls/transfer\_tradeoff\_all.json}.\label{tab:gulls}}
\tablehead{\colhead{checkpoint} & \colhead{FA} & \colhead{FA (w)} & \colhead{R$_{\bmlGullsBudgetLo}$} &
           \colhead{R$_{\bmlGullsBudgetMid}$} & \colhead{R$_{\bmlGullsBudgetHi}$} & \colhead{R$_{\bmlGullsBudgetMid}$ (w)}}
\startdata
\input{outputs/gulls_transfer_table.tex}
\enddata
\end{deluxetable*}

\subsection{What ``recall'' means across two label ontologies}\label{sec:gulls:labels}

GULLS assigns classes by generator; BinML's are observational (\S\ref{sec:detcond}). Applied to RMDC26's noise-free
light curves, with GULLS' errors as $\sigma$, our labelling rule finds no anomaly the policy would claim within one
season in $\bmlGullsUndetPlanet\%$ of 1S2L and $\bmlGullsUndetPlanetBin\%$ of 2S2L events. This depends on the floor,
the window and our selection; it is not a statement about what a survey could detect. On the planetary events with a
claimable anomaly the recommended checkpoint's recall at the frozen threshold is $\bmlGullsRecDetPlanet$ /
$\bmlGullsRecDetPlanetBin$, against $\bmlGullsRecGenPlanet$ / $\bmlGullsRecGenPlanetBin$ on generator labels. It also
flags $\bmlGullsFlagFloorVeto\%$ of the planetary events whose anomaly is significant but below the $0.02$~mag floor,
and $\bmlGullsSingleMisfitK$ of the $\bmlGullsSingleMisfitN$ single lenses whose static refit shows a significant
sub-floor misfit, so its response to sub-floor structure is not specific to planets.

\subsection{Events whose peak falls between seasons}\label{sec:gulls:seasons}

The single-season contract leaves out the $\bmlGullsBetweenPct\%$ of eligible events that peak between seasons. For
the first $\bmlMsN$ such events of each class we scored the high-cadence season on each side of the gap and kept the
larger anomaly probability. A claimable anomaly is visible in a wing for $\bmlMsDetPlanet\%$ of the scorable 1S2L
events, against $\bmlGullsDetPlanet\%$ in season, so the unobserved gap costs $\bmlMsDetLossPlanet$ points of claimable
anomalies. On the events with one, recall at the frozen threshold is lower than in season but comparable at a matched
single-lens budget, so scoring seasons around a gap would need its own operating point. No model recovers anomalies that fall in the
unobserved gaps.

\subsection{The partial-season cascade on RMDC26}\label{sec:gulls:cascade}

We repeated the primary protocol of \S\ref{sec:cascade} on RMDC26 with the recommended checkpoint at the frozen
threshold, with the onset taken from our labelling rule on GULLS' noise-free curve (Table~\ref{tab:cgstrata}). Of the $\bmlCgElig$
eligible binaries, $\bmlCgPrem\%$ are flagged before the onset (95\% interval $\bmlCgPremLo$--$\bmlCgPremHi\%$),
$\bmlCgDet\%$ by the end of the season, and the median lag is $\bmlCgLag$~d. Premature alerts are about as rare as in
the in-house scan of \S\ref{sec:cascade}, but detection is lower. $\bmlCgRmLowmassFrac\%$ of RMDC26's eligible
anomalies have $q \le 10^{-4}$, a regime the in-house scan barely samples, and detection there is
$\bmlCgRmLowmassDet\%$. In the two mass-ratio strata both scans sample, detection is also lower and alerts come later
on RMDC26; these differences are at most nominally resolved, and they mix a different checkpoint with a different
simulator.

Alerts on single lenses set the burden. $\bmlCgSingleAlert\%$ of them raise an alert at some point in the season, a
slightly optimistic figure that is several times the rate on our own simulator with the same checkpoint. If 1\% of
events were planetary binaries, only $\bmlCgPurOne\%$ of alerts would come from a claimable anomaly ($\bmlCgPurFive\%$
at 5\%), and RMDC26 contains no variables or flat sources, so a real stream would be less pure. The low premature-alert
rate holds on another simulator, but at realistic prevalence the alerts need a second stage that removes single-lens
contaminants.

\subsection{What this test does and does not establish}

It establishes that the shipped model's failure on a gapped schedule is a property of the schedule, reproducible
without GULLS data and reduced by augmentation, preferably with the measured pauses; that continued training on a
pool rich in high-magnification single lenses accounts for most of the further reduction in false alarms; and that
finite-source single lenses lower false alarms further at large $\rho/|u_0|$ and raise recall at high budgets, per
simulated event. It does not establish a \Rom{} planet yield: RMDC26's population, detection cut and our selection all
differ from our training population, neither simulator contains real systematics, every fine-tune but the recommended
recipe is a single seed, and RMDC26 was used to choose among checkpoints. Nor does it show that the colour bands carry
anomaly information across simulators: removing them lowers planetary recall, but for the recommended checkpoint mostly
on events without a claimable anomaly. Sub-day single lenses, outside our timescale prior, are mostly
classified \texttt{PeriodicVar}; a model for free-floating planets needs sub-day timescales in its prior.

\section{Discussion}\label{sec:discussion}

BinML is intended as a cheap first-pass triage layer before binary-lens modelling: the completeness-at-fixed-purity
framing exposes the trade-off a survey team must set, and the forward pass is fast enough for repeated survey-scale
scoring. The evaluation uses synthetic photometry, a simulator-provided baseline, a truth-informed onset and half-day
updates, so this is a computational benchmark rather than a deployable broker. An alert several days after the onset
arrives once a short caustic crossing has finished, so for brief planetary anomalies BinML is a post-hoc identifier
rather than a trigger for the feature itself. That latency still serves anomalies that are not brief, and everything
that depends on recognising the event rather than the feature: scheduling denser photometry for the rest of an ongoing
event, initiating colour or parallax campaigns, and prioritising which light curves receive expensive modelling.
Triggering on the anomaly itself would require evaluating at the native cadence, which our grid sensitivity
(\S\ref{sec:cascade}) does not cover. BinML's input is one contiguous season, which leaves out the events that peak
between seasons or in low-cadence seasons (\S\ref{sec:gulls:seasons}); a whole-mission model taking the full light
curve is the natural next version.

\subsection{Ablating the two mechanisms}\label{sec:ablations}

Both methodological claims are testable by removing the mechanism and retraining. Each ablation trains two arms from
scratch on identical shards with identical hyper-parameters and seed, differing only in the stated variable, and
evaluates them on a common held-out set from an unseen seed base (Table~\ref{tab:ablation}). These are small-scale,
single-seed runs (16 shards, $\bmlAbLabelEpochs$ epochs), so absolute values sit below the headline numbers and the
comparison between arms is the result.

\begin{deluxetable}{lcc}
\tablecolumns{3}
\tablecaption{The two ablations. Each pair of arms is trained from scratch on identical shards, differing only in the
stated variable; one seed each. The labelling arms are scored on $\bmlAbLabelNeval$ held-out events, the truncation
arms on $\bmlAbCascN$ eligible binaries revealed in half-day steps against the generator's $7.2$-day onset grid.
\label{tab:ablation}}
\tablehead{\colhead{quantity} & \colhead{with} & \colhead{without}}
\startdata
\sidehead{Detectability-conditioned labels (without: generator intent)}
macro-F1, policy labels & $\bmlAbLabelObsMacroFOne$ & $\bmlAbLabelGenMacroFOne$ \\
macro-F1, generator labels & $\bmlAbLabelObsMacroFOneGen$ & $\bmlAbLabelGenMacroFOneGen$ \\
\texttt{PSPL} F1, policy labels & $\bmlAbLabelObsPsplFOne$ & $\bmlAbLabelGenPsplFOne$ \\
\texttt{NonPSPL} F1, policy labels & $\bmlAbLabelObsNonpsplFOne$ & $\bmlAbLabelGenNonpsplFOne$ \\
completeness, frozen threshold & $\bmlAbLabelObsComp$ & $\bmlAbLabelGenComp$ \\
purity, frozen threshold & $\bmlAbLabelObsPur$ & $\bmlAbLabelGenPur$ \\
\sidehead{Truncation augmentation}
premature fraction, frozen threshold & $\bmlAbCascOnPremThr$ & $\bmlAbCascOffPremThr$ \\
premature fraction, argmax & $\bmlAbCascOnPremArgmax$ & $\bmlAbCascOffPremArgmax$ \\
alerts by the previous grid cut, threshold\tablenotemark{a} & $\bmlAbCascOnUnambThr$ & $\bmlAbCascOffUnambThr$ \\
alerts by the previous grid cut, argmax\tablenotemark{a} & $\bmlAbCascOnUnambArgmax$ & $\bmlAbCascOffUnambArgmax$ \\
detected within the season, threshold & $\bmlAbCascOnDet$ & $\bmlAbCascOffDet$ \\
static macro-F1 & $\bmlAbCascOnMacroFOne$ & $\bmlAbCascOffMacroFOne$ \\
\enddata
\tablenotetext{a}{Event counts. The grid records only that the anomaly was undetectable at the previous cut, so only
alerts at or before it are unambiguously premature, although the first-detectable onset lies earlier still for
$\bmlAbFineBeforePrevCutPct\%$ of the in-house binaries.}
\end{deluxetable}

\paragraph{Detectability-conditioned labelling.} With the training label the only intervention (both arms use the same
policy-conditioned class weights), the arm trained on generator intent loses $\bmlAbLabelGap$ in macro-F1 against the
policy-conditioned label (95\% CI $[\bmlAbLabelGapLo,\bmlAbLabelGapHi]$, paired bootstrap over events). Against the
generator label the ordering reverses, so each arm wins on the ontology it was trained for. The damage concentrates
where the relabelling acts, in \texttt{PSPL} and \texttt{NonPSPL}, and at the frozen threshold the generator-intent arm
flags anomalies at a purity of only $\bmlAbLabelGenPur$, because it was trained to call anomalous the sub-threshold
binaries that make up $\bmlGenNpDemoted\%$ of the stored events of the final-test split.

\begin{figure}[tbp]
\centering
\includegraphics[width=0.98\columnwidth]{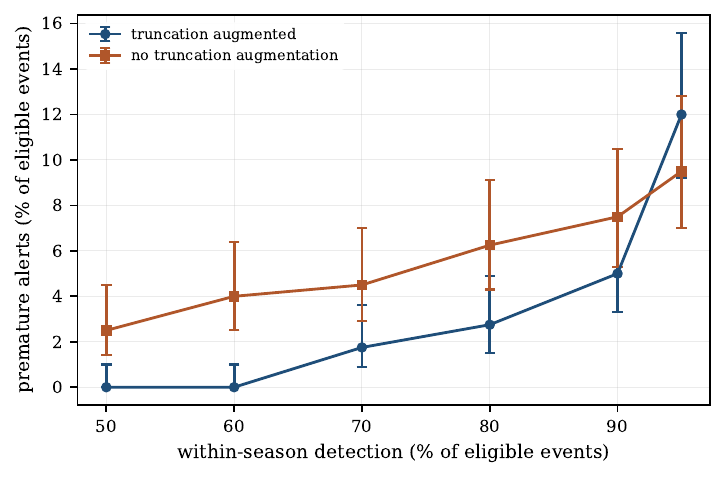}
\caption{Exploratory risk--coverage comparison between the truncation-augmented and unaugmented arms, thresholded
to the same detection count at each point; bars are Wilson 95\% intervals on the eligible-event denominator.
Thresholds and outcomes use the same $N=\bmlMatchN$ events.}
\label{fig:cascade_matched}
\end{figure}

\paragraph{The truncation augmentation: unresolved.} The second ablation does not identify a timing benefit. Counted
against the generator's onset grid, removing the augmentation raises the premature rate at the frozen threshold but
lowers it under argmax. Almost all of the augmented arm's premature alerts, however, fall inside the window the grid
cannot resolve, so the argmax reversal is not established, and at the threshold the augmented arm alerts far less
often, so its lower premature rate does not show a benefit either. The augmentation is also expensive, lowering
detection and static macro-F1 at the same threshold, consistent with the augmented model saying \texttt{NonPSPL} less
often. An exploratory risk--coverage comparison on stored traces (Figure~\ref{fig:cascade_matched}), thresholding each
arm to the same detection fraction, gives the augmented arm fewer premature alerts from $0.50$ through $0.90$
detection ($\bmlMatchOnSixty\%$ against $\bmlMatchOffSixty\%$ at $0.60$), reversing at $0.95$; because thresholds and
outcomes use the same events and one seed per arm, it is descriptive, not confirmatory. A causal timing claim needs
thresholds selected on disjoint prefixes, held-out paired evaluation and repeated seeds.

The natural next step is validation on real events in the model's own regime, with faint-source false anomalies, the
baseline estimate and the colour calibration as the priorities.

\section{Conclusion}\label{sec:conclusion}

BinML is a compact multi-band classifier for progressively revealed, synthetic \Rom{}-like light curves, trained on
labels that follow an adopted detectability policy and the revealed part of the season. Its strongest results, ranked
at the end of \S\ref{sec:intro}, are its anomaly recovery on complete seasons, the need for policy-conditioned labels,
the finding that the survey's observing pauses cause most of its failure on RMDC26 and that gap augmentation
removes most of that failure, and the rarity of premature streaming alerts. All are conditional on the simulation, its detectability floor and its
anomaly prevalence, and none is a planet yield. The remaining tests are retraining under another detectability floor,
an estimated-baseline ablation, repeated training seeds for the released model, a streaming threshold calibrated on
disjoint prefixes, a whole-mission model, the binary-source degeneracy, sub-day timescales in the prior, and validation
on real photometry. The released code and weights provide a rebuildable benchmark.

\begin{acknowledgments}
I thank the gravitational lensing group at the Astronomisches Rechen-Institut (ARI), Zentrum für
Astronomie der Universität Heidelberg, and in particular Yiannis Tsapras, for scientific feedback
and discussions that shaped this work.
Simulations were run on Amazon Web Services (AWS) EC2, and
model development used a combination of local Apple Silicon hardware and cloud GPU credits from
AWS and Modal; I gratefully acknowledge both for computational credits. This work made use of
\textsc{VBBinaryLensing} \citep{Bozza2018} and the OGLE variable-star catalogues
\citep{Soszynski2013,Soszynski2014}. In the interest of transparency, I note that AI assistants
(Anthropic's Claude and OpenAI's GPT) were used to assist with code development, refactoring, and
manuscript editing; all scientific content, results, and conclusions are my own and were checked
against the underlying data.
\end{acknowledgments}

\software{NumPy \citep{harris2020}, SciPy \citep{virtanen2020}, PyTorch \citep{paszke2019},
scikit-learn \citep{scikit-learn}, Matplotlib \citep{hunter2007},
VBBinaryLensing \citep{Bozza2018}, Astropy \citep{astropy2022}}

\facilities{AWS, Modal}

\section*{Data availability}
\sloppy     
BinML, its trained weights and the full simulation-to-inference pipeline are openly available at
\url{https://github.com/kunalb541/BinML}. Every data-derived number, table and figure in this paper is generated by
the build script from the artifacts distributed with a release, in continuous integration from a clean checkout;
method and configuration constants, and the training settings and measurements of Appendix~\ref{app:infra}, are
typed. The frozen evaluation artifact (per-event logits, labels, weights, parameters and the test index, with a
hashed manifest) supports \S\ref{sec:results}--\ref{sec:limits}. The stress numbers re-reduce from their archived
per-event inputs alone (\code{validation/stress\_rescore\_archive/}); the floor, colour-calibration and every-class
stream results keep their per-event inputs in \code{validation/referee\_round\_archive/} but are reduced from the
runner's work directory (a reduction from the archive alone is not implemented); the full stress set's
$\bmlStressN$ million per-event predictions and the stage-5 weights are not distributed; and the no-blue-band slice
is read from the archived \code{metrics.json}. The RMDC26 release \citep{RGESPIT2026} is public (CC0) on the Hugging
Face Hub at \code{RGES-PIT/MachineLearning} (pinned revision \code{a338d5bab441b5caf551d2fea9469aadfdc81ec1});
\code{validation/gulls/rmdc26\_scores.csv.gz} holds every scored event's anomaly probability for every checkpoint,
from which the RMDC26 tables regenerate, and the recommended checkpoint is released as
\code{binml/weights/binml-gapaware.pt}. The scan, sub-day, relabelling, floor, between-season, occupancy,
noise-model, schedule and dataset-fact results rest on per-event data extracted from the release and regenerate by rerunning
their scripts on the pinned revision. Several archived runs have provenance limitations (uncommitted working trees
or missing hashes), recorded in the artifacts and in \code{validation/gulls/PROVENANCE.md}. The training set is
available on request and regenerates from the released simulation code; regenerated outside the original unpinned
cloud environment the data are close but not identical (for two held-out shards $\bmlRefMatchPct\%$ of the events
reproduce; the regenerated stress tiers label $\bmlStressNatAnomDeficit\%$ and $\bmlStressWidesepAnomDeficit\%$
fewer detectable anomalies), and the stress sweeps regenerate only with
\code{run\_shard --legacy-oor-mix --legacy-t0-pad}. Reproducing the checkpoints means rerunning that generation and
the training of Appendix~\ref{app:infra}.

\fussy
\appendix

\section{Simulation and training infrastructure}\label{app:infra}
\sloppy     

The simulated data were generated on Amazon Web Services in the \texttt{\bmlSimRegion} region, mostly on
transient (Spot) instances of $\bmlSimVcpus$ virtual CPUs; the generator is embarrassingly parallel, one process
per self-contained shard seeded by its index, so a lost shard costs only itself. The same code, with the seed
bases given in Table~\ref{tab:stress}, produced the stress set. The fleets' software environment was not pinned, so a shard
regenerated elsewhere is close to, but not identical with, the original. We did not retain throughput or billing
records for these runs.

The released checkpoint is the last of $\bmlTrainStages$ stages, five of them warm-started from the previous one,
each keeping its epoch with the highest validation \texttt{NonPSPL} F1. Every stage used AdamW (weight decay
$0.01$), a one-cycle schedule (15\% warm-up, cosine decay) and cross-entropy with class-balanced weights (the
selection weights of \S\ref{sec:eval}, rescaled so that every class carries the same total weight). The base model
trained from scratch on $\bmlTrainBaseEvents$ natural-prior events (peak learning rate $4\times10^{-4}$, batch size
512, factor 2 on the anomaly class); stage 2 dropped that factor ($1.2\times10^{-4}$); stage 3 added the truncation
augmentation on half of all examples ($3\times10^{-5}$); stage 4 added enriched pools of 15 targeted regimes,
among them the low-$q$ and faint-source ($m = 23.5$--$25$) regimes ($5\times10^{-5}$, batch size 384 from here on);
stage 5 applied the detectability floor to truncated periodic classes; and stage 6 relabelled truncated binaries
as \texttt{PSPL} until their recorded onset and added pools of separations $s = 3$--$8$, timescales
$t_{\rm E} = 0.3$--$10$~d and further faint sources, $\bmlTrainFinalEvents$ million events in all, for
$\bmlTrainEpochs$ epochs; the released checkpoint is its zero-based epoch 4. Seeds are fixed ($\bmlSeedTrain$).
The fine-tunes of \S\ref{sec:limits} and \S\ref{sec:gulls} warm-start from the released weights or the
gap-augmented checkpoint with batch size 256 and the factor 2 on the anomaly class, at peak learning rates of
$5\times10^{-5}$ (colour calibration) and $10^{-4}$ (RMDC26). Every stage was trained on a personal computer
(\bmlTrainDevice) at $\bmlTrainEpsLo$--$\bmlTrainEpsHi$ training events per second including data loading,
augmentation and the validation pass; the $\bmlTrainStages$ stages took about $\bmlTrainHours$~hours of wall-clock,
about $\bmlTrainHoursTypical$ with a typical epoch in place of one stretched by a system sleep (which the throughput
range excludes). The compactness of the network is what keeps
training and survey-scale inference within reach of a single workstation.

\fussy
\section{Training-seed spread and source-size dependence on RMDC26}\label{app:rmdc26}

Table~\ref{tab:rho} gives the single-lens false-alarm rate of every checkpoint of Table~\ref{tab:gulls} in six bins
of $\rho/|u_0|$, the ratio of source radius to impact parameter, which the finite-source fine-tunes of
\S\ref{sec:gulls:results} were designed to lower; Table~\ref{tab:seeds} gives the spread of three training seeds of
the recommended recipe, against which every difference between single runs in \S\ref{sec:gulls} is read.

\begin{deluxetable*}{lcccccc}
\tablecaption{Fraction of single lenses over the frozen threshold by $\rho/|u_0|$ bin, per simulated event, for the
checkpoints of Table~\ref{tab:gulls}. Generated from \code{validation/gulls/transfer\_tradeoff\_all.json}.\label{tab:rho}}
\tablehead{\colhead{checkpoint} & \colhead{$<0.03$} & \colhead{0.03--0.1} & \colhead{0.1--0.3} & \colhead{0.3--1} &
           \colhead{1--3} & \colhead{$> 3$}}
\startdata
\input{outputs/gulls_rho_table.tex}
\enddata
\end{deluxetable*}

\begin{deluxetable*}{lcccccccccc}
\tabletypesize{\scriptsize}
\tablecaption{Differences between single training runs on RMDC26 against the spread of three seeds of the
recommended recipe: FA is the change in single-lens false-alarm rate at the frozen threshold (points), R$_x$ the
change in 1S2L recall at a single-lens budget of $x\%$, ``mean'' the change in mean recall over budgets up to
30\%; (w) columns weight by event rate; ``rec.'' is the recommended recipe. The first row is the range over its
three seeds; bold entries exceed it at the same budget and weighting (compared at full precision). The ``measured pauses'' row
compares the two schedule arms of Table~\ref{tab:gap} (another pool, from the shipped weights). Generated from \code{validation/gulls/transfer\_tradeoff\_all.json}.\label{tab:seeds}}
\tablehead{\colhead{comparison} & \colhead{FA} & \colhead{R$_{\bmlGullsBudgetLo}$} & \colhead{R$_{\bmlGullsBudgetMid}$} &
           \colhead{R$_{\bmlGullsBudgetHi}$} & \colhead{mean} & \colhead{FA (w)} & \colhead{R$_{\bmlGullsBudgetLo}$ (w)} &
           \colhead{R$_{\bmlGullsBudgetMid}$ (w)} & \colhead{R$_{\bmlGullsBudgetHi}$ (w)} & \colhead{mean (w)}}
\startdata
\input{outputs/gulls_seed_table.tex}
\enddata
\end{deluxetable*}

\section{Second-order results}\label{app:robust}

This appendix holds the numbers behind the robustness statements of \S\ref{sec:cascade}--\ref{sec:gulls}: the fidelity
of the approximate training labels (Table~\ref{tab:labelfid}), the every-class stream (Table~\ref{tab:stream}), the
operating point under changed assumptions (Tables~\ref{tab:robust} and \ref{tab:density}), the cascade on RMDC26
(Table~\ref{tab:cgstrata}), the alert policy (Table~\ref{tab:policy}), the stress set (Table~\ref{tab:stress}) and
the other RMDC26 checks (Table~\ref{tab:rmdcchecks}). Every entry is a generated macro, like every number in the text.

\begin{deluxetable}{lc}
\tablecolumns{2}
\tablecaption{Disagreement of the approximate training labels with the label rule itself, on one training shard
($\bmlTruthN$ events, $\bmlTruthReps$ truncations each, noise-free signal stored), in per cent of presentations.
Generated from \code{validation/truth\_relabel\_impact.json}.\label{tab:labelfid}}
\tablehead{\colhead{presentation} & \colhead{disagreement (\%)}}
\startdata
\sidehead{Truncated seasons (the cascade labels of \S\ref{sec:cascade})}
binaries, released labels\tablenotemark{a} & $\bmlTruthTruncNonLegacy$ \\
binaries, stored signal and half-day onset & $\bmlTruthTruncNonFixed$ \\
long-period variables & $\bmlTruthTruncLpv$ \\
periodic variables & $\bmlTruthTruncPer$ \\
single lenses & $\bmlTruthTruncPspl$ \\
eruptive variables & $\bmlTruthTruncErupt$ \\
\sidehead{Binaries under the measured RMDC26 pauses (Table~\ref{tab:gap})}
caustic-in-gap relabel on\tablenotemark{b} & $\bmlTruthSeasonsOn$ \\
caustic-in-gap relabel off\tablenotemark{c} & $\bmlTruthSeasonsOff$ \\
\enddata
\tablenotetext{a}{About half of these are still \texttt{PSPL} after the anomaly had become detectable.}
\tablenotetext{b}{Applied to the epochs that survive the pauses, the relabel gives these binaries a single-lens label
although their surviving anomaly would still be claimed.}
\tablenotetext{c}{These binaries keep a binary label that the surviving epochs do not support.}
\end{deluxetable}

\begin{deluxetable}{lcc}
\tablecaption{The every-class stream of \S\ref{sec:cascade}: $\bmlRefStreamN$ events of all six classes from two
held-out shards, revealed in half-day steps and scored at the frozen threshold; $\bmlRefValPct\%$ of them are rows on
which that threshold was chosen. (w): population-weighted. Generated from
\code{validation/referee\_round.json}.\label{tab:stream}}
\tablehead{\colhead{quantity} & \colhead{three bands} & \colhead{F146 alone}}
\startdata
alerts per 1,000 events per day & $\bmlRefStreamAlertsDay$ & $\bmlRefStreamFAlertsDay$ \\
alert purity at $\bmlRefStreamPrev\%$ prevalence (\%) & $\bmlRefStreamPurity$ & $\bmlRefStreamFPurity$ \\
\quad at 1\% prevalence (\%) & $\bmlRefStreamPurOne$ & $\bmlRefStreamFPurOne$ \\
\quad at 0.1\% prevalence (\%) & $\bmlRefStreamPurTenth$ & $\bmlRefStreamFPurTenth$ \\
\texttt{NonPSPL} events alerting (\%) & $\bmlRefStreamAlertNonpspl$ & $\bmlRefStreamFAlertNonpspl$ \\
single lenses alerting (\%, w) & $\bmlRefStreamAlertPsplW$ & $\bmlRefStreamFAlertPsplW$ \\
\quad from demoted binaries (\%, w) & $\bmlRefStreamDemoted$ & $\bmlRefStreamFDemoted$ \\
generated single lenses alerting & $\bmlRefStreamGenK$/$\bmlRefStreamGenN$ & $\bmlRefStreamFGenK$/$\bmlRefStreamFGenN$ \\
flat sources and variables alerting & $\bmlRefStreamVarAlerts$ & $\bmlRefStreamFVarAlerts$ \\
eligible binaries alerting early (\%)\tablenotemark{a} & $\bmlRefStreamPrem$ & $\bmlRefStreamFPrem$ \\
median lag of the other alerts (d) & $\bmlRefStreamLag$ & $\bmlRefStreamFLag$ \\
\enddata
\tablenotetext{a}{Before the half-day onset, of the $\bmlRefStreamElig$ eligible \texttt{NonPSPL} events.}
\end{deluxetable}

\begin{deluxetable}{lcccc}
\tablecolumns{5}
\tabletypesize{\footnotesize}
\tablecaption{The complete-season operating point under changed assumptions. Prevalence rows re-weight the frozen test
set by a pure prior shift. Floor and colour rows regenerate two held-out shards ($\bmlRefN$ events at the adopted floor)
and score them with the released model at its frozen threshold. Cadence rows retrain the whole pipeline, one seed per
arm, and compare average precision (AP) on their own held-out sets.\label{tab:robust}}
\tablehead{\colhead{setting} & \colhead{prev.\ (\%)} & \colhead{compl.} & \colhead{purity} & \colhead{AP}}
\startdata
\sidehead{Anomaly prevalence (prior shift of the frozen test set)}
simulated mixture & $\bmlPriorPiZero$ & $\bmlCompleteness$ & $\bmlPurity$ & $\bmlAP$ \\
fixed threshold & 1 & $\bmlCompleteness$ & $\bmlPurityOnePct$ & \nodata \\
fixed threshold & 0.1 & $\bmlCompleteness$ & $\bmlPurityTenthPct$ & \nodata \\
re-tuned, purity $\bmlPrevPurTarget$ & 1 & $\bmlPrevCompOne$ & $\bmlPrevPurOne$ & \nodata \\
re-tuned, purity $\bmlPrevPurTarget$ & 0.1 & $\bmlPrevCompTenth$ & $\bmlPrevPurTenth$ & \nodata \\
\sidehead{Detectability floor (two regenerated shards)}
0.01~mag & $\bmlRefFloorPrevLo$ & $\bmlRefFloorCompLo$ & $\bmlRefFloorPurLo$ & $\bmlRefFloorApLo$ \\
0.02~mag (adopted) & $\bmlRefFloorPrevMid$ & $\bmlRefFloorCompMid$ & $\bmlRefFloorPurMid$ & $\bmlRefFloorApMid$ \\
0.05~mag & $\bmlRefFloorPrevHi$ & $\bmlRefFloorCompHi$ & $\bmlRefFloorPurHi$ & $\bmlRefFloorApHi$ \\
\sidehead{Colour calibration (same shards)}
as trained & \nodata & $\bmlRefColCompTrained$ & $\bmlRefColPurTrained$ & $\bmlRefColApTrained$ \\
audited F087 and F213 & \nodata & $\bmlRefColCompAudited$ & $\bmlRefColPurAudited$ & $\bmlRefColApAudited$ \\
\sidehead{F146 cadence (retrained, one seed per arm)}
15 minutes & \nodata & \nodata & \nodata & $\bmlCadFifteenAp$ \\
12 minutes & \nodata & \nodata & \nodata & $\bmlCadTwelveAp$ \\
\enddata
\tablecomments{The floor draws overlap only partly: $\bmlRefFloorShareLo\%$ and $\bmlRefFloorShareHi\%$ of the
adopted-floor events recur at $0.01$ and $0.05$~mag. Under the audited calibration the periodic-variable F1 falls from
$\bmlRefColFonePerTrained$ to $\bmlRefColFonePerAudited$, because the model calls more flat sources periodic and more
single lenses eruptive. The audit finds our F146 zeropoint accurate to $0.03$~mag and the F087 and F213 zeropoints
optimistic by about $0.10$ and $0.14$~mag; at equal exposure the real F087 saturates about $1.3$~mag brighter than
F146, whereas ours saturates fainter. The corrected values are recorded in the released code. At 12 minutes no per-class F1 differs by more than $\bmlCadMaxFOneDelta$
from the 15-minute arm. Generated from \code{validation/referee\_round.json},
\code{validation/cadence\_result.json} and the frozen evaluation artifact.}
\end{deluxetable}

\begin{deluxetable}{ccccc}
\tablecaption{Anomaly recall of the released model on $\bmlGapN$ events thinned to the same number of F146 visits per
day in three arrangements: random uniform, an eight-hour nightly window as for a ground network, and a gap-free regular
grid. ``Empty'' is the percentage of two-hour bins that uniform sampling leaves empty; the nightly window leaves at
least $\bmlGapEmptyNightly\%$. At full cadence the same events give $\bmlGapFull$. Generated from
\code{validation/gap\_matched\_result.json}.\label{tab:density}}
\tablehead{\colhead{visits per day} & \colhead{uniform} & \colhead{nightly} & \colhead{regular} & \colhead{empty (\%)}}
\startdata
$\bmlGapVisitsA$ & $\bmlGapUniformA$ & $\bmlGapNightlyA$ & $\bmlGapRegularA$ & $\bmlGapEmptyUniformA$ \\
$\bmlGapVisitsB$ & $\bmlGapUniformB$ & $\bmlGapNightlyB$ & $\bmlGapRegularB$ & $\bmlGapEmptyUniformB$ \\
$\bmlGapVisitsC$ & $\bmlGapUniformC$ & $\bmlGapNightlyC$ & $\bmlGapRegularC$ & $\bmlGapEmptyUniformC$ \\
\enddata
\end{deluxetable}

\begin{deluxetable}{lcccc}
\tablecolumns{5}
\tabletypesize{\footnotesize}
\tablecaption{The partial-season cascade on RMDC26 (recommended checkpoint) against the in-house scan of
\S\ref{sec:cascade} (shipped checkpoint, our simulator): F146 alone, half-day steps and the frozen threshold unless
marked. The RMDC26 scan covers the first $\bmlCgNsingle$ scored single lenses and $\bmlCgNplanet$ events of each
planetary class. $N$ counts eligible binaries; premature and detected (det.) are percentages of them, with the premature count
in parentheses; lags are medians over non-premature alerts. Generated from \code{validation/gulls/cascade\_gulls.json} and
\code{validation/cascade\_reproduce\_result.json}.\label{tab:cgstrata}}
\tablehead{\colhead{sample} & \colhead{$N$} & \colhead{premature (\%)} & \colhead{det.\ (\%)} &
\colhead{lag (d)}}
\startdata
\sidehead{All eligible binaries}
RMDC26 & $\bmlCgElig$ & $\bmlCgPrem$ [$\bmlCgPremLo$, $\bmlCgPremHi$] & $\bmlCgDet$ & $\bmlCgLag$ \\
ours & $\bmlCascN$ & $\bmlCascPrematurePct$ [$\bmlCascPrematureLo$, $\bmlCascPrematureHi$] & $\bmlCascDetFrac$ & $\bmlCascMedianLagNonPrem$ \\
\sidehead{High planet-like ratios, $10^{-3} < q \le 10^{-2}$}
RMDC26 & $\bmlCgRmGiantN$ & $\bmlCgRmGiantPrem$ ($\bmlCgRmGiantPremK$) & $\bmlCgRmGiantDet$ & $\bmlCgRmGiantLag$ \\
ours & $\bmlCgInGiantN$ & $\bmlCgInGiantPrem$ ($\bmlCgInGiantPremK$) & $\bmlCgInGiantDet$ & $\bmlCgInGiantLag$ \\
\sidehead{Intermediate ratios, $10^{-4} < q \le 10^{-3}$}
RMDC26 & $\bmlCgRmNeptuneN$ & $\bmlCgRmNeptunePrem$ ($\bmlCgRmNeptunePremK$) & $\bmlCgRmNeptuneDet$ & $\bmlCgRmNeptuneLag$ \\
ours & $\bmlCgInNeptuneN$ & $\bmlCgInNeptunePrem$ ($\bmlCgInNeptunePremK$) & $\bmlCgInNeptuneDet$ & $\bmlCgInNeptuneLag$ \\
\sidehead{Low ratios, $q \le 10^{-4}$}
RMDC26 & $\bmlCgRmLowmassN$ & $\bmlCgRmLowmassPrem$ & $\bmlCgRmLowmassDet$ & $\bmlCgRmLowmassLag$ \\
\sidehead{RMDC26, all eligible binaries, other settings}
three bands & $\bmlCgElig$ & $\bmlCgPremThree$ & $\bmlCgDetThree$ & $\bmlCgLagThree$ \\
threshold $\bmlSidecarThr$ & $\bmlCgElig$ & $\bmlCgPremCal$ & $\bmlCgDetCal$ & $\bmlCgLagCal$ \\
\enddata
\tablecomments{Stratum comparisons: premature rates do not differ resolvably (Fisher $p \ge \bmlCgPremFisherMin$).
Detection is lower on RMDC26 in both strata, nominally resolved only at high planet-like ratios ($p =
\bmlCgGiantDetFisher$, one of six comparisons; $p = \bmlCgNeptuneDetFisher$ at intermediate ratios, on
$\bmlCgInNeptuneN$ in-house events). Alerts come later by $\bmlCgNeptuneLagDiff$~d at intermediate ratios (bootstrap
95\% interval $\bmlCgNeptuneLagDiffLo$--$\bmlCgNeptuneLagDiffHi$~d, at the edge of resolution) and $\bmlCgGiantLagDiff$~d
at high ratios ($\bmlCgGiantLagDiffLo$ to $\bmlCgGiantLagDiffHi$~d, unresolved). The in-house scan has only
$\bmlCgInLowmassN$ eligible events at $q \le 10^{-4}$, and $\bmlCgRmStellarFrac\%$ of RMDC26's have $q > 10^{-2}$.
Single lenses: $\bmlCgSingleAlert\%$ (95\% $\bmlCgSingleAlertLo$--$\bmlCgSingleAlertHi\%$; $\bmlCgSingleAlertW\%$ w)
raise an alert during the season, $\bmlCgSingleAlertDay$ per 1,000 single lenses per day, and $\bmlCgSingleAlertCal\%$
at threshold $\bmlSidecarThr$; this sample flags $\bmlCgSingleFullWindow\%$ of single lenses on the complete season with
F146 alone against $\bmlCgSingleAllFone\%$ for all scored ones, so the burden is slightly optimistic. Our simulator,
same checkpoint: $\bmlRefRecSinglePct\%$ ($\bmlRefRecSingleK$ of $\bmlRefRecSingleN$). Alerts from a claimable anomaly
at a planetary prevalence of 1\%: $\bmlCgPurOne\%$ ($\bmlCgPurOneCal\%$ at threshold $\bmlSidecarThr$); 5\%:
$\bmlCgPurFive\%$; RMDC26's rate-weighted planetary fraction: $\bmlCgPurRmdc\%$.}
\end{deluxetable}

\begin{deluxetable*}{lcccc}
\tablecaption{Premature-alert rate and within-season detection under different onset definitions and alert
policies, on the same $\bmlCascN$ eligible binaries from one stored scan. Intervals are Wilson $95\%$ on the
eligible denominator; ``median lag'' is over alerts that were not premature. Generated from
\code{validation/cascade\_reproduce\_result.json}.\label{tab:policy}}
\tablehead{\colhead{variation} & \colhead{premature (\% eligible)} & \colhead{95\% CI (\%)} &
           \colhead{alerted (\%)} & \colhead{median lag (d)}}
\startdata
\input{outputs/cascade_policy_table.tex}
\enddata
\tablenotetext{a}{The primary protocol: F146 only, half-day grid, single threshold crossing, first-detectable onset.
Every other row changes one of those choices.}
\end{deluxetable*}

\begin{deluxetable*}{llcccc}
\tabletypesize{\footnotesize}
\tablecaption{Stress numbers of the released model and its predecessor. ``Full set'' is the
$\bmlStressN$-million-event stress set scored with the stage-5 checkpoint; ``subset'' is its first shards
regenerated with the same seeds (a new realisation, not the same events) and scored with both checkpoints. Recall
and precision are per label, argmax class, weighted by the inverse keep probability; $N$ counts events with the
class label (for precision, the detectable anomalies; for macro-F1, all events). Single-lens rows keep the generated single lenses with a \texttt{PSPL} label; ``called anomalies'' is
the fraction whose argmax class is \texttt{NonPSPL} (above the frozen threshold in parentheses); ``corrected''
regenerates the sub-day tier with the peak times drawn for the sub-day timescales; ``microlensing'' rows take every
\texttt{PSPL}-labelled event. \code{validation/stress\_rescore\_local.json},
\code{paper/results/stress\_report.json}.\label{tab:stress}}
\tablehead{\colhead{regime} & \colhead{quantity} & \colhead{full set, stage 5 ($N$)} &
\colhead{subset, stage 5} & \colhead{subset, released} & \colhead{$N$ (subset)}}
\startdata
natural & macro-F1 & $\bmlStressMacroF$ ($\bmlStressNatN$M) & $\bmlStressFiveSubMacroF$ & $\bmlStressRelMacroF$ & $\bmlStressSubNat$ \\
natural & anomaly recall & $\bmlStressSuiteNatNp$ ($\bmlStressNatNpN$) & $\bmlStressFiveSubNatNp$ & $\bmlStressRelNatNp$ & $\bmlStressRelNatNpN$ \\
natural & anomaly precision & $\bmlStressSuiteNatNpPrec$ & $\bmlStressFiveSubNatNpPrec$ & $\bmlStressRelNatNpPrec$ & $\bmlStressRelNatNpPrecN$ \\
natural & microlensing: called anomalies & \nodata & \nodata & $\bmlStressRelNatMlFa\%$ ($\bmlStressRelNatMlAlert\%$) & $\bmlStressRelNatPsplN$ \\
low $q$ ($10^{-6}$--$10^{-3}$) & anomaly recall & $\bmlStressSuitePlanetNp$ ($\bmlStressPlanetNpN$) & $\bmlStressFiveSubPlanetNp$ & $\bmlStressRelPlanetNp$ & $\bmlStressRelPlanetNpN$ \\
low $q$ & anomaly precision & $\bmlStressSuitePlanetPrec$ & $\bmlStressFiveSubPlanetPrec$ & $\bmlStressRelPlanetPrec$ & $\bmlStressRelPlanetPrecN$ \\
wide $s$ ($5$--$12$) & anomaly recall & $\bmlStressSuiteWidesep$ ($\bmlStressWidesepN$) & $\bmlStressFiveSubWidesep$ & $\bmlStressRelWidesep$ & $\bmlStressRelWidesepN$ \\
long $P$ ($60$--$200$~d) & \texttt{PeriodicVar} recall & $\bmlStressSuiteLongp$ ($\bmlStressLongpN$) & $\bmlStressFiveSubLongp$ & $\bmlStressRelLongp$ & $\bmlStressRelLongpN$ \\
sub-day $t_{\rm E}$ ($0.2$--$1$~d) & \texttt{PSPL} recall & $\bmlStressSuiteShortte$ ($\bmlStressShortteN$) & $\bmlStressFiveSubShortte$ & $\bmlStressRelShortte$ & $\bmlStressRelShortteN$ \\
 & single lenses: \texttt{PSPL} & \nodata & $\bmlStressFiveSubShortteSingle$ & $\bmlStressRelShortteSingle$ & $\bmlStressRelShortteSingleN$ \\
 & single lenses: called anomalies & \nodata & $\bmlStressFiveSubShortteSingleNp\%$ ($\bmlStressFiveSubShortteSingleAlert\%$) & $\bmlStressRelShortteSingleNp\%$ ($\bmlStressRelShortteSingleAlert\%$) & $\bmlStressRelShortteSingleN$ \\
 & corrected: single lenses \texttt{PSPL} & \nodata & $\bmlStressFiveSubShortteCurSingle$ & $\bmlStressRelShortteCurSingle$ & $\bmlStressRelShortteCurSingleN$ \\
 & corrected: called anomalies & \nodata & $\bmlStressFiveSubShortteCurSingleNp\%$ ($\bmlStressFiveSubShortteCurSingleAlert\%$) & $\bmlStressRelShortteCurSingleNp\%$ ($\bmlStressRelShortteCurSingleAlert\%$) & $\bmlStressRelShortteCurSingleN$ \\
faint ($m = 25$--$27.5$) & \texttt{PSPL} recall & $\bmlStressSuiteFaintPspl$ ($\bmlStressFaintPsplN$) & $\bmlStressFiveSubFaintPspl$ & $\bmlStressRelFaintPspl$ & $\bmlStressRelFaintPsplN$ \\
 & single lenses: \texttt{PSPL} & \nodata & $\bmlStressFiveSubFaintSingle$ & $\bmlStressRelFaintSingle$ & $\bmlStressRelFaintSingleN$ \\
 & microlensing: called anomalies & \nodata & \nodata & $\bmlStressRelFaintMlFa\%$ ($\bmlStressRelFaintMlAlert\%$) & $\bmlStressRelFaintPsplN$ \\
 & anomaly precision & $\bmlStressSuiteFaintPrec$ ($\bmlStressFaintNpN$) & $\bmlStressFiveSubFaintPrec$ & $\bmlStressRelFaintPrec$ & $\bmlStressRelFaintPrecN$ \\
\enddata
\tablecomments{The set was drawn with seed base $\bmlSeedStress$ (training: $\bmlSeedTrain$) and scored in July 2026
with the stage-5 checkpoint (Appendix~\ref{app:infra}). The subset ($\bmlStressSubN$ events) is a new realisation,
because the set's cloud environment was not pinned: its natural tier labels $\bmlStressNatAnomDeficit\%$ fewer
detectable anomalies than the set and its wide-separation sweep $\bmlStressWidesepAnomDeficit\%$ fewer. Stage~5
reproduces the set's other numbers on the subset to $\bmlStressSubDiffMed$ at the median, so checkpoints are compared
within the subset. The low-$q$ and faint ($m = 23.5$--$25$) regimes were training pools from stage~4, and stage~6 added
pools overlapping the wide-separation and sub-day sweeps. The set's sub-day \texttt{PSPL} recall mixes in demoted
binaries of ordinary timescale ($\bmlStressShortteDemotedShare\%$ of the weighted \texttt{PSPL} labels in the
regenerated tier), which the model recovers. Reweighted to the natural class mix, the faint events give anomaly
precision $\bmlStressFaintPrecNatMix$ against $\bmlStressRelNatNpPrec$ for the natural population, so faint photometry,
not the class mix, drives most of the fall; in the low-$q$ regime precision falls only through prevalence (at the
natural prevalence it would be $\bmlStressRelPlanetPrecNat$).}
\end{deluxetable*}

\begin{deluxetable*}{lll}
\tablecolumns{3}
\tabletypesize{\scriptsize}
\tablecaption{Second-order checks on RMDC26 (\S\ref{sec:gulls}), per simulated event unless marked (w). FA is the
single-lens false-alarm rate at the frozen threshold, R$_{\bmlGullsBudgetMid}$ the 1S2L recall at a
$\bmlGullsBudgetMid\%$ single-lens budget; ``shipped'' and ``rec.'' are the released and the recommended checkpoints.
Generated from the artifacts in \code{validation/gulls/}; the comparisons with our own simulator from
\code{validation/stress\_rescore\_local.json} and the priors of Table~\ref{tab:simulation}.\label{tab:rmdcchecks}}
\tablehead{\colhead{check} & \colhead{result} & \colhead{comparison}}
\startdata
\sidehead{Inputs outside our training priors (scored events)}
baseline brighter than 20~mag & 1S1L $\bmlGullsBrightSingle\%$, planetary $\bmlGullsBrightPlanetLo$--$\bmlGullsBrightPlanetHi\%$ & none in our prior \\
blend fraction below our prior's minimum & $\bmlGullsFsLowLo$--$\bmlGullsFsLowHi\%$ by class & none in our prior \\
single lenses with $t_{\rm E} < 3$~d & $\bmlGullsShortSingle\%$ ($\bmlGullsShortSingleW\%$ w) & $\bmlPriorShortPct\%$ of our prior \\
sub-day catalogue single lenses (not scored) & $\bmlGullsSubdaySingle\%$ & \nodata \\
1S2L passing the host amplitude cut & $\bmlGullsWidePass\%$ at $s>2$ & $\bmlGullsResonantPass\%$ at $0.5\le s<2$ \\
\sidehead{Input contract}
raw-observation binning (shipped) & FA $\bmlGullsRawpoolFa\%$ & 15-min epochs $\bmlGullsFaShipped\%$ \\
partial 2-h bins set to full (rec.)\tablenotemark{a} & FA $\bmlOccFaOne\%$, recall $\bmlOccRecOne$ & as observed $\bmlOccFaObs\%$, $\bmlOccRecObs$ \\
\sidehead{Further fine-tunes and ablations}
GULLS-matched noise\tablenotemark{b} & FA $\bmlGullsFaNoisy\%$, R$_{\bmlGullsBudgetMid}$ $\bmlGullsRecNoisy$ & finite source $\bmlGullsFaFspl\%$, $\bmlGullsRecFspl$ \\
smooth finite-source magnification & recall within $\bmlGullsEsplDiffMax$ at every budget & finite source \\
colour bands removed ($\bmlGullsNcolour$ checkpoints) & recall lower by $\bmlGullsColourGainLo$--$\bmlGullsColourGainHi$ & \nodata \\
\quad rec., F146 alone / three bands\tablenotemark{c} & flags $\bmlGullsColUndetOne$ / $\bmlGullsColUndetThree$ & recall $\bmlGullsColDetOne$ / $\bmlGullsColDetThree$ \\
\sidehead{Operating point of the recommended recipe}
own threshold (90\% purity, paused seasons) & $\bmlSidecarThr$ & $\bmlSidecarThrLo$--$\bmlSidecarThrHi$ over slices\tablenotemark{d} \\
\quad RMDC26 FA over that range & $\bmlSidecarFaLo$--$\bmlSidecarFaHi\%$ & $\bmlSidecarFa\%$ at $\bmlSidecarThr$ \\
\quad three seeds, each at its own threshold & FA $\bmlSeedOwnFaLo$--$\bmlSeedOwnFaHi\%$, recall $\bmlSeedOwnRecLo$--$\bmlSeedOwnRecHi$ & \nodata \\
AP on our seasons with the pauses & rec.\ $\bmlSidecarHeldAp$, three seeds span $\bmlSeedHeldApRange$ & finite source $\bmlFsplHeldAp$ \\
\sidehead{Label ontology (first $\bmlGullsTruthNSingle$ single lenses, $\bmlGullsTruthNPlanet$ per planetary class)}
no claimable anomaly (planetary, pooled) & $\bmlGullsFailChi\%$ fail \dchisq{}, $\bmlGullsFloorVeto\%$ under the floor & \nodata \\
claimable 1S2L, floor 0.005 / 0.02 / 0.05~mag & $\bmlGullsFloorDetLo$ / $\bmlGullsDetPlanet$ / $\bmlGullsFloorDetHi\%$ & \nodata \\
rec.\ flags without a claimable anomaly & $\bmlGullsFlagUndet\%$ of planetary events & \nodata \\
rec.\ flags on sub-floor anomalies, per bin\tablenotemark{e} & $\bmlGullsFloorFlagThreeLo$--$\bmlGullsFloorFlagThreeHi\%$ & \nodata \\
rec.\ recall on claimable anomalies & $\bmlGullsRecChiLo$ (weakest) & $\bmlGullsRecChiHi$ above $\Delta\chi^2 = 10^5$ \\
\sidehead{Between seasons (first $\bmlMsN$ events per class, rec.)}
1S2L bordered by a high-cadence season & $\bmlMsScorablePlanet\%$ & \nodata \\
claimable anomaly visible in a wing & 1S2L $\bmlMsDetPlanet\%$, 2S2L $\bmlMsDetPlanetBin\%$ & in season $\bmlGullsDetPlanet\%$, $\bmlGullsDetPlanetBin\%$ \\
FA & $\bmlMsFa\%$ & \nodata \\
recall on claimable, frozen threshold & $\bmlMsRecDetPlanet$ / $\bmlMsRecDetPlanetBin$ & in season $\bmlGullsRecDetPlanet$ / $\bmlGullsRecDetPlanetBin$ \\
1S2L recall at the $\bmlGullsBudgetMid\%$ budget\tablenotemark{f} & $\bmlMsRecBudgetPlanet$ & in season $\bmlGullsRecDetBudgetPlanet$ \\
\sidehead{Sub-day single lenses, outside our timescale prior}
rec.\ FA & $\bmlGullsSubdayFa\%$ of $\bmlGullsSubdayN$ & in support $\bmlGullsFaCombined\%$ \\
most probable class \texttt{PeriodicVar} & $\bmlGullsSubdayPerLo$--$\bmlGullsSubdayPerHi\%$ by checkpoint & \nodata \\
shipped FA at $t_{\rm E} = 0.25$--$1$~d\tablenotemark{g} & $\bmlGullsSubdayShippedMatchedFa\%$ & our sweep $\bmlStressShortteCurMatchedAlert\%$ \\
\enddata
\tablenotetext{a}{On $\bmlOccN$ inputs; RMDC26's colour visits leave about $\bmlGullsPartialBinsPct\%$ of the 2-h F146 bins
partly occupied, which our training data never contain.}
\tablenotetext{b}{The finite-source recipe with a background that reproduces GULLS' errors, up to
$\bmlGullsNoiseFaint$ times ours at 24--25~mag.}
\tablenotetext{c}{At the $\bmlGullsBudgetMid\%$ budget: the flag rate on planetary events without a claimable anomaly,
and recall on those with one.}
\tablenotetext{d}{The 68\% range of the threshold over 200 random 20\% slices of the held-out pool, which is why the
threshold is set on the whole pool.}
\tablenotetext{e}{In every amplitude bin below the $0.02$~mag floor, for anomalies that are significant but sub-floor.}
\tablenotetext{f}{A threshold set on only $\bmlMsBudgetExceed$ single-lens exceedances.}
\tablenotetext{g}{Timescale alone therefore does not explain the in-house sub-day failure of \S\ref{sec:limits}.}
\end{deluxetable*}

\bibliographystyle{aasjournalv7}
\bibliography{refs}

\end{document}

%% file: paper_macros.tex
\newcommand{\bmlNtest}{360{,}472}
\newcommand{\bmlNpool}{450{,}589}
\newcommand{\bmlNval}{90{,}117}
\newcommand{\bmlCompleteness}{0.879}
\newcommand{\bmlCompletenessPct}{87.9}
\newcommand{\bmlCompletenessLo}{0.876}
\newcommand{\bmlCompletenessHi}{0.882}
\newcommand{\bmlPurity}{0.908}
\newcommand{\bmlPurityTarget}{0.90}
\newcommand{\bmlAP}{0.952}
\newcommand{\bmlMacroF}{0.919}
\newcommand{\bmlFlatR}{0.960}
\newcommand{\bmlFlatP}{0.982}
\newcommand{\bmlFlatF}{0.971}
\newcommand{\bmlPSPLR}{0.936}
\newcommand{\bmlPSPLP}{0.988}
\newcommand{\bmlPSPLF}{0.962}
\newcommand{\bmlNonPSPLR}{0.948}
\newcommand{\bmlNonPSPLP}{0.716}
\newcommand{\bmlNonPSPLF}{0.816}
\newcommand{\bmlPeriodicVarR}{0.990}
\newcommand{\bmlPeriodicVarP}{0.952}
\newcommand{\bmlPeriodicVarF}{0.971}
\newcommand{\bmlLongPeriodVarR}{0.982}
\newcommand{\bmlLongPeriodVarP}{0.851}
\newcommand{\bmlLongPeriodVarF}{0.912}
\newcommand{\bmlEruptiveR}{0.985}
\newcommand{\bmlEruptiveP}{0.795}
\newcommand{\bmlEruptiveF}{0.880}

\newcommand{\bmlSliceStrongAnom}{0.972}
\newcommand{\bmlSupFlat}{115{,}862}
\newcommand{\bmlSupPSPL}{104{,}890}
\newcommand{\bmlSupNonPSPL}{42{,}805}
\newcommand{\bmlSupPeriodicVar}{32{,}102}
\newcommand{\bmlSupLongPeriodVar}{30{,}584}
\newcommand{\bmlSupEruptive}{34{,}229}
\newcommand{\bmlRelabelled}{39.5}
\newcommand{\bmlNonpsplKept}{37.4}
\newcommand{\bmlNonpsplToPspl}{54.6}
\newcommand{\bmlLpvToFlat}{63.6}
\newcommand{\bmlNonpsplKeptW}{8.2}
\newcommand{\bmlNonpsplToPsplW}{79.9}
\newcommand{\bmlCascN}{1{,}000}
\newcommand{\bmlCascDetFrac}{89.0}
\newcommand{\bmlCascPrematurePct}{1.6}
\newcommand{\bmlCascPrematureLo}{1.0}
\newcommand{\bmlCascPrematureHi}{2.6}

\newcommand{\bmlCascMedianLagNonPrem}{+5.0}

\newcommand{\bmlCascPrematurePersistPct}{4.5}

\newcommand{\bmlCascMedianLagPersist}{+4.5}
\newcommand{\bmlCascOnsetShift}{3.7}
\newcommand{\bmlCascNonMonotone}{187}

\newcommand{\bmlCascArgmaxPct}{12.7}

\newcommand{\bmlPrevCompOne}{0.735}
\newcommand{\bmlPrevPurOne}{0.925}

\newcommand{\bmlPrevCompTenth}{0.513}
\newcommand{\bmlPrevPurTenth}{1.000}

\newcommand{\bmlPrevPurTarget}{0.90}
\newcommand{\bmlStressN}{14.9}
\newcommand{\bmlStressNatN}{4.5}
\newcommand{\bmlStressMacroF}{0.927}
\newcommand{\bmlSeedTrain}{20260720}
\newcommand{\bmlSeedStress}{900000000}

\newcommand{\bmlStressRelMacroF}{0.919}
\newcommand{\bmlStressFiveSubMacroF}{0.927}
\newcommand{\bmlStressSubNat}{119{,}510}
\newcommand{\bmlStressSubN}{255{,}481}
\newcommand{\bmlStressRelNatNp}{0.962}
\newcommand{\bmlStressFiveSubNatNp}{0.956}
\newcommand{\bmlStressSuiteNatNp}{0.941}
\newcommand{\bmlStressRelNatNpN}{13{,}896}
\newcommand{\bmlStressRelNatNpPrec}{0.726}
\newcommand{\bmlStressFiveSubNatNpPrec}{0.758}
\newcommand{\bmlStressSuiteNatNpPrec}{0.752}
\newcommand{\bmlStressRelNatNpPrecN}{13{,}896}
\newcommand{\bmlStressRelPlanetNp}{0.909}
\newcommand{\bmlStressFiveSubPlanetNp}{0.889}
\newcommand{\bmlStressSuitePlanetNp}{0.884}
\newcommand{\bmlStressRelPlanetNpN}{804}
\newcommand{\bmlStressRelPlanetPrec}{0.325}
\newcommand{\bmlStressFiveSubPlanetPrec}{0.347}
\newcommand{\bmlStressSuitePlanetPrec}{0.360}
\newcommand{\bmlStressRelPlanetPrecN}{804}
\newcommand{\bmlStressRelWidesep}{0.328}
\newcommand{\bmlStressFiveSubWidesep}{0.281}
\newcommand{\bmlStressSuiteWidesep}{0.222}
\newcommand{\bmlStressRelWidesepN}{64}
\newcommand{\bmlStressRelLongp}{0.044}
\newcommand{\bmlStressFiveSubLongp}{0.052}
\newcommand{\bmlStressSuiteLongp}{0.054}
\newcommand{\bmlStressRelLongpN}{1{,}505}
\newcommand{\bmlStressRelShortte}{0.564}
\newcommand{\bmlStressFiveSubShortte}{0.532}
\newcommand{\bmlStressSuiteShortte}{0.524}
\newcommand{\bmlStressRelShortteN}{2{,}433}
\newcommand{\bmlStressRelFaintPspl}{0.590}
\newcommand{\bmlStressFiveSubFaintPspl}{0.550}
\newcommand{\bmlStressSuiteFaintPspl}{0.491}
\newcommand{\bmlStressRelFaintPsplN}{766}
\newcommand{\bmlStressRelFaintPrec}{0.026}
\newcommand{\bmlStressFiveSubFaintPrec}{0.029}
\newcommand{\bmlStressSuiteFaintPrec}{0.033}
\newcommand{\bmlStressRelFaintPrecN}{64}

\newcommand{\bmlStressSubDiffMed}{0.008}
\newcommand{\bmlStressNatAnomDeficit}{2.3}
\newcommand{\bmlStressWidesepAnomDeficit}{27}
\newcommand{\bmlStressShortteCurMatchedAlert}{33}

\newcommand{\bmlStressFaintPrecNatMix}{0.152}

\newcommand{\bmlStressRelShortteSingle}{0.285}
\newcommand{\bmlStressRelShortteSingleNp}{69}
\newcommand{\bmlStressRelShortteSingleAlert}{35}
\newcommand{\bmlStressFiveSubShortteSingle}{0.230}
\newcommand{\bmlStressFiveSubShortteSingleNp}{53}
\newcommand{\bmlStressFiveSubShortteSingleAlert}{20}
\newcommand{\bmlStressRelShortteSingleN}{2{,}185}

\newcommand{\bmlStressShortteDemotedShare}{43}
\newcommand{\bmlStressRelShortteCurSingle}{0.274}
\newcommand{\bmlStressRelShortteCurSingleNp}{71}
\newcommand{\bmlStressRelShortteCurSingleAlert}{37}
\newcommand{\bmlStressFiveSubShortteCurSingle}{0.215}
\newcommand{\bmlStressFiveSubShortteCurSingleNp}{55}
\newcommand{\bmlStressFiveSubShortteCurSingleAlert}{21}
\newcommand{\bmlStressRelShortteCurSingleN}{2{,}740}

\newcommand{\bmlStressRelFaintSingle}{0.510}

\newcommand{\bmlStressFiveSubFaintSingle}{0.487}

\newcommand{\bmlStressRelFaintSingleN}{659}

\newcommand{\bmlStressRelNatMlFa}{3.3}
\newcommand{\bmlStressRelNatMlAlert}{0.85}

\newcommand{\bmlStressRelPlanetPrecNat}{0.816}

\newcommand{\bmlStressRelFaintMlFa}{26}
\newcommand{\bmlStressRelFaintMlAlert}{12}

\newcommand{\bmlStressRelNatPsplN}{34{,}683}

\newcommand{\bmlStressNatNpN}{535{,}700}
\newcommand{\bmlStressPlanetNpN}{8{,}243}
\newcommand{\bmlStressWidesepN}{438}
\newcommand{\bmlStressLongpN}{7{,}494}
\newcommand{\bmlStressShortteN}{12{,}122}
\newcommand{\bmlStressFaintPsplN}{3{,}721}
\newcommand{\bmlStressFaintNpN}{331}
\newcommand{\bmlGapN}{120}
\newcommand{\bmlGapVisitsA}{32}
\newcommand{\bmlGapUniformA}{0.775}
\newcommand{\bmlGapNightlyA}{0.000}
\newcommand{\bmlGapRegularA}{0.617}
\newcommand{\bmlGapEmptyUniformA}{4}
\newcommand{\bmlGapVisitsB}{25}
\newcommand{\bmlGapUniformB}{0.308}
\newcommand{\bmlGapNightlyB}{0.000}
\newcommand{\bmlGapRegularB}{0.592}
\newcommand{\bmlGapEmptyUniformB}{9}
\newcommand{\bmlGapVisitsC}{19}
\newcommand{\bmlGapUniformC}{0.000}
\newcommand{\bmlGapNightlyC}{0.000}
\newcommand{\bmlGapRegularC}{0.567}
\newcommand{\bmlGapEmptyUniformC}{16}

\newcommand{\bmlGapEmptyNightly}{59}
\newcommand{\bmlGapFull}{0.942}
\newcommand{\bmlQStellarComp}{0.887}
\newcommand{\bmlQStellarN}{35{,}181}
\newcommand{\bmlQGiantComp}{0.888}
\newcommand{\bmlQGiantN}{5{,}147}
\newcommand{\bmlQNeptuneComp}{0.797}
\newcommand{\bmlQNeptuneN}{1{,}798}
\newcommand{\bmlQLowmassComp}{0.588}
\newcommand{\bmlQLowmassN}{679}

\newcommand{\bmlAbCascN}{300}
\newcommand{\bmlAbCascOnPremThr}{0.123}
\newcommand{\bmlAbCascOnPremArgmax}{0.370}
\newcommand{\bmlAbCascOnDet}{0.643}
\newcommand{\bmlAbCascOnMacroFOne}{0.828}
\newcommand{\bmlAbCascOffPremThr}{0.193}
\newcommand{\bmlAbCascOffPremArgmax}{0.273}
\newcommand{\bmlAbCascOffDet}{0.993}
\newcommand{\bmlAbCascOffMacroFOne}{0.866}

\newcommand{\bmlAbCascOnUnambThr}{0}

\newcommand{\bmlAbCascOnUnambArgmax}{9}

\newcommand{\bmlAbCascOffUnambThr}{32}

\newcommand{\bmlAbCascOffUnambArgmax}{45}

\newcommand{\bmlAbFineBeforePrevCutPct}{7}
\newcommand{\bmlAbLabelObsMacroFOne}{0.822}
\newcommand{\bmlAbLabelObsMacroFOneGen}{0.467}
\newcommand{\bmlAbLabelObsPsplFOne}{0.885}
\newcommand{\bmlAbLabelObsNonpsplFOne}{0.592}
\newcommand{\bmlAbLabelObsComp}{0.705}
\newcommand{\bmlAbLabelObsPur}{0.802}
\newcommand{\bmlAbLabelGenMacroFOne}{0.456}
\newcommand{\bmlAbLabelGenMacroFOneGen}{0.703}
\newcommand{\bmlAbLabelGenPsplFOne}{0.000}
\newcommand{\bmlAbLabelGenNonpsplFOne}{0.145}
\newcommand{\bmlAbLabelGenComp}{0.964}
\newcommand{\bmlAbLabelGenPur}{0.102}

\newcommand{\bmlAbLabelGap}{0.366}
\newcommand{\bmlAbLabelGapLo}{0.361}
\newcommand{\bmlAbLabelGapHi}{0.371}
\newcommand{\bmlAbLabelNeval}{45{,}070}
\newcommand{\bmlAbLabelEpochs}{10}
\newcommand{\bmlMatchN}{400}
\newcommand{\bmlMatchOnSixty}{0.0}
\newcommand{\bmlMatchOffSixty}{4.0}

\newcommand{\bmlCadMaxFOneDelta}{0.021}

\newcommand{\bmlCadFifteenAp}{0.827}
\newcommand{\bmlCadTwelveAp}{0.830}

\newcommand{\bmlBaseBinml}{0.843}
\newcommand{\bmlBaseGbt}{0.436}
\newcommand{\bmlBaseLogistic}{0.371}
\newcommand{\bmlBasePspl}{0.545}
\newcommand{\bmlBaseNtest}{3{,}600}
\newcommand{\bmlBasePrev}{4.1}
\newcommand{\bmlInferEps}{1{,}015}
\newcommand{\bmlInferMs}{0.99}
\newcommand{\bmlInferCores}{10}
\newcommand{\bmlInferCpu}{Apple M5}
\newcommand{\bmlInferThreads}{10}

\newcommand{\bmlLPVtoPSPL}{0.009}

\newcommand{\bmlSimVcpus}{2}

\newcommand{\bmlSimRegion}{eu-central-1}
\newcommand{\bmlTrainDevice}{Apple M-series GPU (MPS)}

\newcommand{\bmlTrainHours}{22}
\newcommand{\bmlTrainHoursTypical}{17}
\newcommand{\bmlTrainStages}{6}
\newcommand{\bmlTrainFinalEvents}{1.9}
\newcommand{\bmlTrainBaseEvents}{540{,}952}

\newcommand{\bmlTrainEpsLo}{376}
\newcommand{\bmlTrainEpsHi}{656}
\newcommand{\bmlTrainEpochs}{6}
\newcommand{\bmlSliceDeepPlanet}{0.892}

\newcommand{\bmlSliceSuzuki}{0.905}
\newcommand{\bmlSliceFaint}{0.943}
\newcommand{\bmlSliceNoBlue}{0.918}
\newcommand{\bmlNparams}{505{,}479}
\newcommand{\bmlNtokens}{156}

\newcommand{\bmlBinsF}{864}
\newcommand{\bmlEpochsF}{6{,}912}
\newcommand{\bmlCadence}{15}

\newcommand{\bmlAPoracle}{0.964}
\newcommand{\bmlAPnet}{0.952}
\newcommand{\bmlPriorPiZero}{5.6}
\newcommand{\bmlPurityOnePct}{0.627}
\newcommand{\bmlPurityTenthPct}{0.143}
\newcommand{\bmlConfNpToPspl}{4.9}
\newcommand{\bmlConfPsplToNp}{3.5}
\newcommand{\bmlGenNpDemoted}{19.9}
\newcommand{\bmlNoFilterBlue}{21.6}
\newcommand{\bmlEffMedian}{0.974}

\newcommand{\bmlNpToPsplWidePct}{56}
\newcommand{\bmlDetWidePct}{11}
\newcommand{\bmlSTopBin}{2.9}

\newcommand{\bmlFpDemotedPct}{94.4}
\newcommand{\bmlPsplToNpDemotedPct}{95.0}

\newcommand{\bmlDetStellarPct}{82}

\newcommand{\bmlEffMin}{0.51}

\newcommand{\bmlWideMissLo}{26}
\newcommand{\bmlWideMissHi}{30}

\newcommand{\bmlEffWideBigqLo}{0.69}
\newcommand{\bmlEffWideBigqHi}{0.71}

\newcommand{\bmlEffLowqHi}{0.91}

\newcommand{\bmlCalibLowWeightPct}{81}
\newcommand{\bmlCalibMidScore}{0.26}
\newcommand{\bmlCalibMidFreq}{0.041}
\newcommand{\bmlCalibMidFreqStored}{0.16}
\newcommand{\bmlCalibMidScoreStored}{0.29}
\newcommand{\bmlCalibEceMidPct}{64}
\newcommand{\bmlCalibTopScore}{0.99}
\newcommand{\bmlCalibTopFreq}{0.90}
\newcommand{\bmlECE}{0.053}
\newcommand{\bmlBrier}{0.021}

%% file: gulls_macros.tex
\newcommand{\bmlThreshold}{0.904}
\newcommand{\bmlGapSensNone}{0.93}
\newcommand{\bmlGapSensTwo}{0.86}

\newcommand{\bmlGullsNcatSingle}{299{,}466}
\newcommand{\bmlGullsNcatPlanet}{35{,}647}
\newcommand{\bmlGullsNcatPlanetBin}{42{,}886}

\newcommand{\bmlGullsSubdaySingle}{33}

\newcommand{\bmlGullsEligibleN}{100{,}935}

\newcommand{\bmlGullsBetweenPct}{22.0}

\newcommand{\bmlGullsN}{56{,}975}
\newcommand{\bmlGullsNSingle}{33{,}353}
\newcommand{\bmlGullsNPlanet}{11{,}388}
\newcommand{\bmlGullsNPlanetBin}{12{,}234}

\newcommand{\bmlGullsQmedPlanet}{1.4\times10^{-4}}

\newcommand{\bmlGullsBinSrcPct}{55}

\newcommand{\bmlGullsWidePass}{10}

\newcommand{\bmlGullsResonantPass}{85}
\newcommand{\bmlGullsBrightSingle}{10}

\newcommand{\bmlGullsBrightPlanetLo}{21}
\newcommand{\bmlGullsBrightPlanetHi}{23}
\newcommand{\bmlGullsFsLowLo}{21}
\newcommand{\bmlGullsFsLowHi}{35}

\newcommand{\bmlGullsSeasonDays}{70.7}
\newcommand{\bmlGullsPauseHoursLo}{43}
\newcommand{\bmlGullsPauseHoursHi}{44}

\newcommand{\bmlGullsPartialBinsPct}{35}

\newcommand{\bmlPriorShortPct}{1.8}
\newcommand{\bmlGullsRawpoolFa}{45.6}

\newcommand{\bmlGullsBudgetLo}{2.0}
\newcommand{\bmlGullsBudgetMid}{5.2}
\newcommand{\bmlGullsBudgetHi}{11.7}
\newcommand{\bmlGullsFaShipped}{35.6}
\newcommand{\bmlGullsRecShipped}{0.214}

\newcommand{\bmlGullsFaGapaware}{11.6}
\newcommand{\bmlGullsRecGapaware}{0.295}

\newcommand{\bmlGullsFaFspl}{4.8}
\newcommand{\bmlGullsRecFspl}{0.390}

\newcommand{\bmlGullsRhoHiFspl}{0.288}

\newcommand{\bmlGullsFaFsplOne}{5.2}

\newcommand{\bmlGullsFaNoisy}{12.1}
\newcommand{\bmlGullsRecNoisy}{0.298}

\newcommand{\bmlGullsFaCombined}{6.3}

\newcommand{\bmlGullsNcheckpoints}{14}
\newcommand{\bmlGullsShortSingle}{38}
\newcommand{\bmlGullsShortSingleW}{16}

\newcommand{\bmlGullsNeffSingle}{8{,}309}
\newcommand{\bmlGullsNeffPlanet}{2{,}841}

\newcommand{\bmlGullsSeasonWins}{6}
\newcommand{\bmlGullsNseasons}{6}

\newcommand{\bmlGullsEsplDiffMax}{0.001}

\newcommand{\bmlGullsColourGainLo}{0.042}
\newcommand{\bmlGullsColourGainHi}{0.068}
\newcommand{\bmlGullsNcolour}{4}

\newcommand{\bmlGullsTruthNSingle}{1{,}600}
\newcommand{\bmlGullsTruthNPlanet}{2{,}500}

\newcommand{\bmlGullsUndetPlanet}{44}
\newcommand{\bmlGullsUndetPlanetBin}{46}
\newcommand{\bmlGullsDetPlanet}{56}
\newcommand{\bmlGullsDetPlanetBin}{54}

\newcommand{\bmlGullsFailChi}{26}
\newcommand{\bmlGullsFloorVeto}{19}

\newcommand{\bmlGullsRecDetPlanet}{0.543}
\newcommand{\bmlGullsRecDetPlanetBin}{0.621}
\newcommand{\bmlGullsRecGenPlanet}{0.416}
\newcommand{\bmlGullsRecGenPlanetBin}{0.449}
\newcommand{\bmlGullsFlagUndet}{25}
\newcommand{\bmlGullsFlagFloorVeto}{37}
\newcommand{\bmlGullsSingleMisfitK}{5}
\newcommand{\bmlGullsSingleMisfitN}{20}

\newcommand{\bmlGullsFloorFlagThreeLo}{35}
\newcommand{\bmlGullsFloorFlagThreeHi}{40}

\newcommand{\bmlGullsRecChiLo}{0.24}
\newcommand{\bmlGullsRecChiHi}{0.89}
\newcommand{\bmlGullsColDetOne}{0.546}
\newcommand{\bmlGullsColDetThree}{0.575}
\newcommand{\bmlGullsColUndetOne}{0.174}
\newcommand{\bmlGullsColUndetThree}{0.248}

\newcommand{\bmlGullsRecDetBudgetPlanet}{0.53}

\newcommand{\bmlGullsFloorDetLo}{70}
\newcommand{\bmlGullsFloorDetHi}{40}
\newcommand{\bmlGullsSubdayN}{1{,}385}

\newcommand{\bmlGullsSubdayFa}{1.6}

\newcommand{\bmlGullsSubdayPerLo}{60}
\newcommand{\bmlGullsSubdayPerHi}{93}

\newcommand{\bmlGullsSubdayShippedMatchedFa}{4.3}

\newcommand{\bmlGullsNoiseFaint}{2.64}

\newcommand{\bmlSidecarThr}{0.956}
\newcommand{\bmlSidecarThrLo}{0.947}
\newcommand{\bmlSidecarThrHi}{0.965}
\newcommand{\bmlSidecarFa}{2.4}
\newcommand{\bmlSidecarRecPlanet}{0.29}
\newcommand{\bmlSidecarRecPlanetBin}{0.33}
\newcommand{\bmlSidecarFaLo}{1.8}
\newcommand{\bmlSidecarFaHi}{3.1}

\newcommand{\bmlSidecarHeldAp}{0.893}

\newcommand{\bmlSidecarFaW}{3.5}

\newcommand{\bmlFsplHeldAp}{0.874}

\newcommand{\bmlOccN}{6{,}024}
\newcommand{\bmlOccFaObs}{6.8}
\newcommand{\bmlOccFaOne}{5.9}
\newcommand{\bmlOccRecObs}{0.42}
\newcommand{\bmlOccRecOne}{0.33}
\newcommand{\bmlGapHeldN}{24{,}011}

\newcommand{\bmlGapShippedPsplClean}{0.94}
\newcommand{\bmlGapShippedPsplSched}{0.03}
\newcommand{\bmlGapShippedFlatClean}{0.96}
\newcommand{\bmlGapShippedFlatSched}{0.17}

\newcommand{\bmlGapApShipped}{0.169}

\newcommand{\bmlGapApRandNorelabel}{0.911}

\newcommand{\bmlGapApSeasons}{0.921}

\newcommand{\bmlMsN}{1{,}000}

\newcommand{\bmlMsScorablePlanet}{91}

\newcommand{\bmlMsDetPlanet}{44}

\newcommand{\bmlMsDetLossPlanet}{12}
\newcommand{\bmlMsDetPlanetBin}{34}

\newcommand{\bmlMsFa}{0.7}

\newcommand{\bmlMsRecDetPlanet}{0.43}
\newcommand{\bmlMsRecDetPlanetBin}{0.47}

\newcommand{\bmlMsRecBudgetPlanet}{0.54}

\newcommand{\bmlMsBudgetExceed}{38}

\newcommand{\bmlCgElig}{1{,}667}
\newcommand{\bmlCgPrem}{2.2}
\newcommand{\bmlCgPremLo}{1.6}
\newcommand{\bmlCgPremHi}{3.0}
\newcommand{\bmlCgLag}{+6.5}
\newcommand{\bmlCgDet}{61}
\newcommand{\bmlCgSingleAlert}{6.2}
\newcommand{\bmlCgSingleAlertDay}{0.86}
\newcommand{\bmlCgSingleAlertW}{8.9}
\newcommand{\bmlCgPurOne}{5}
\newcommand{\bmlCgPurFive}{21}
\newcommand{\bmlCgPurRmdc}{49}
\newcommand{\bmlCgPremCal}{1.3}
\newcommand{\bmlCgDetCal}{50}
\newcommand{\bmlCgLagCal}{+8.0}
\newcommand{\bmlCgSingleAlertCal}{3.2}
\newcommand{\bmlCgPurOneCal}{8}
\newcommand{\bmlCgInGiantN}{138}
\newcommand{\bmlCgInGiantDet}{89}
\newcommand{\bmlCgInGiantPrem}{1.4}
\newcommand{\bmlCgInGiantLag}{+4.5}
\newcommand{\bmlCgInNeptuneN}{48}
\newcommand{\bmlCgInNeptuneDet}{73}
\newcommand{\bmlCgInNeptunePrem}{4.2}
\newcommand{\bmlCgInNeptuneLag}{+4.5}
\newcommand{\bmlCgNsingle}{3{,}000}

\newcommand{\bmlCgPremThree}{1.1}
\newcommand{\bmlCgDetThree}{59}
\newcommand{\bmlCgLagThree}{+11.5}

\newcommand{\bmlCgRmGiantN}{149}

\newcommand{\bmlCgRmGiantDet}{80}
\newcommand{\bmlCgRmGiantPrem}{1.3}
\newcommand{\bmlCgRmGiantLag}{+5.0}

\newcommand{\bmlCgRmNeptuneN}{826}

\newcommand{\bmlCgRmNeptuneDet}{66}
\newcommand{\bmlCgRmNeptunePrem}{2.5}
\newcommand{\bmlCgRmNeptuneLag}{+6.5}

\newcommand{\bmlCgRmLowmassN}{668}
\newcommand{\bmlCgRmLowmassFrac}{40}
\newcommand{\bmlCgRmLowmassDet}{51}
\newcommand{\bmlCgRmLowmassPrem}{2.1}
\newcommand{\bmlCgRmLowmassLag}{+7.5}

\newcommand{\bmlCgInLowmassN}{9}
\newcommand{\bmlCgNplanet}{1{,}500}

\newcommand{\bmlCgSingleAlertLo}{5.4}
\newcommand{\bmlCgSingleAlertHi}{7.1}
\newcommand{\bmlCgSingleFullWindow}{4.8}
\newcommand{\bmlCgSingleAllFone}{5.8}
\newcommand{\bmlCgRmStellarFrac}{1}
\newcommand{\bmlCgRmGiantPremK}{2}
\newcommand{\bmlCgInGiantPremK}{2}

\newcommand{\bmlCgRmNeptunePremK}{21}
\newcommand{\bmlCgInNeptunePremK}{2}

\newcommand{\bmlCgGiantLagDiff}{0.5}
\newcommand{\bmlCgNeptuneLagDiff}{2}
\newcommand{\bmlCgGiantLagDiffLo}{-0.5}
\newcommand{\bmlCgGiantLagDiffHi}{+2}
\newcommand{\bmlCgNeptuneLagDiffLo}{0}
\newcommand{\bmlCgNeptuneLagDiffHi}{4.5}
\newcommand{\bmlCgPremFisherMin}{0.36}
\newcommand{\bmlCgGiantDetFisher}{0.035}
\newcommand{\bmlCgNeptuneDetFisher}{0.35}
\newcommand{\bmlRefFloorPrevLo}{6.5}
\newcommand{\bmlRefFloorCompLo}{0.808}
\newcommand{\bmlRefFloorPurLo}{0.961}
\newcommand{\bmlRefFloorApLo}{0.943}

\newcommand{\bmlRefFloorPrevMid}{5.5}
\newcommand{\bmlRefFloorCompMid}{0.891}
\newcommand{\bmlRefFloorPurMid}{0.913}
\newcommand{\bmlRefFloorApMid}{0.958}

\newcommand{\bmlRefFloorPrevHi}{4.2}
\newcommand{\bmlRefFloorCompHi}{0.948}
\newcommand{\bmlRefFloorPurHi}{0.766}
\newcommand{\bmlRefFloorApHi}{0.934}

\newcommand{\bmlRefN}{15{,}016}

\newcommand{\bmlRefFloorShareLo}{22}
\newcommand{\bmlRefFloorShareHi}{5}
\newcommand{\bmlRefValPct}{15}
\newcommand{\bmlRefMatchPct}{75}

\newcommand{\bmlRefColCompTrained}{0.891}
\newcommand{\bmlRefColPurTrained}{0.913}
\newcommand{\bmlRefColApTrained}{0.958}

\newcommand{\bmlRefColFonePerTrained}{0.970}

\newcommand{\bmlRefColCompAudited}{0.888}
\newcommand{\bmlRefColPurAudited}{0.919}
\newcommand{\bmlRefColApAudited}{0.957}

\newcommand{\bmlRefColFonePerAudited}{0.949}

\newcommand{\bmlRefStreamN}{15{,}016}
\newcommand{\bmlRefStreamAlertsDay}{0.77}
\newcommand{\bmlRefStreamPurity}{89}

\newcommand{\bmlRefStreamAlertNonpspl}{89.9}
\newcommand{\bmlRefStreamAlertPsplW}{1.0}
\newcommand{\bmlRefStreamPrev}{5.5}
\newcommand{\bmlRefStreamPurOne}{58}
\newcommand{\bmlRefStreamPurTenth}{12}

\newcommand{\bmlRefStreamDemoted}{98}
\newcommand{\bmlRefStreamGenK}{3}
\newcommand{\bmlRefStreamGenN}{1{,}759}

\newcommand{\bmlRefStreamVarAlerts}{0}
\newcommand{\bmlRefStreamElig}{1{,}753}

\newcommand{\bmlRefStreamPrem}{0.7}

\newcommand{\bmlRefStreamLag}{+6.5}

\newcommand{\bmlRefStreamFAlertsDay}{0.98}
\newcommand{\bmlRefStreamFPurity}{67}

\newcommand{\bmlRefStreamFAlertNonpspl}{86.4}
\newcommand{\bmlRefStreamFAlertPsplW}{3.9}

\newcommand{\bmlRefStreamFPurOne}{26}
\newcommand{\bmlRefStreamFPurTenth}{3}

\newcommand{\bmlRefStreamFDemoted}{93}
\newcommand{\bmlRefStreamFGenK}{51}
\newcommand{\bmlRefStreamFGenN}{1{,}759}

\newcommand{\bmlRefStreamFVarAlerts}{4}

\newcommand{\bmlRefStreamFPrem}{1.0}

\newcommand{\bmlRefStreamFLag}{+5.0}
\newcommand{\bmlRefRecSingleK}{31}
\newcommand{\bmlRefRecSingleN}{1{,}759}
\newcommand{\bmlRefRecSinglePct}{1.8}

\newcommand{\bmlTruthN}{7{,}403}
\newcommand{\bmlTruthReps}{4}
\newcommand{\bmlTruthTruncPspl}{5.0}
\newcommand{\bmlTruthTruncLpv}{16.3}
\newcommand{\bmlTruthTruncPer}{8.7}
\newcommand{\bmlTruthTruncErupt}{3.1}
\newcommand{\bmlTruthTruncNonLegacy}{10.8}

\newcommand{\bmlTruthTruncNonFixed}{2.4}

\newcommand{\bmlTruthSeasonsOn}{9.4}
\newcommand{\bmlTruthSeasonsOff}{2.5}

\newcommand{\bmlSeedRecLo}{0.349}
\newcommand{\bmlSeedRecHi}{0.391}

\newcommand{\bmlSeedFaLo}{4.7}
\newcommand{\bmlSeedFaHi}{7.3}

\newcommand{\bmlSeedHeldApRange}{0.018}

\newcommand{\bmlSeedOwnFaLo}{2.4}
\newcommand{\bmlSeedOwnFaHi}{3.0}
\newcommand{\bmlSeedOwnRecLo}{0.259}
\newcommand{\bmlSeedOwnRecHi}{0.294}

%% file: outputs/gulls_gap_table.tex
shipped & 0.959 & 0.169 & 0.03 & 0.17 & 0.84 & 0.375 \\
gap augmentation, g08e12 (other pool) & 0.952 & 0.896 & 0.89 & 0.97 & 0.92 & 0.875 \\
random gaps & 0.951 & 0.910 & 0.91 & 0.98 & 0.92 & 0.896 \\
random gaps, relabel off & 0.952 & 0.911 & 0.91 & 0.97 & 0.92 & 0.899 \\
first-season mask, relabel off & 0.952 & 0.568 & 0.41 & 0.76 & 0.98 & 0.674 \\
measured seasons, relabel off & 0.948 & 0.921 & 0.91 & 0.97 & 0.94 & 0.899 \\

%% file: outputs/gulls_transfer_table.tex
shipped & 35.6 & 38.3 & 0.122 & 0.214 & 0.313 & 0.144 \\
gap augmentation (g08e12) & 11.6 & 13.5 & 0.185 & 0.295 & 0.457 & 0.336 \\
\quad + point-source control & 6.4 & 8.6 & 0.244 & 0.361 & 0.485 & 0.374 \\
\quad + finite source & 4.8 & 7.6 & 0.265 & 0.390 & 0.533 & 0.383 \\
\quad + finite source, pauses (rec.) & 6.3 & 8.4 & 0.273 & 0.391 & 0.531 & 0.407 \\
\qquad same recipe, seed 2 & 4.7 & 5.8 & 0.232 & 0.349 & 0.503 & 0.386 \\
\qquad same recipe, seed 3 & 7.3 & 9.7 & 0.233 & 0.358 & 0.514 & 0.385 \\

%% file: outputs/gulls_rho_table.tex
shipped & 0.402 & 0.314 & 0.297 & 0.262 & 0.271 & 0.258 \\
gap augmentation (g08e12) & 0.046 & 0.100 & 0.229 & 0.429 & 0.646 & 0.674 \\
\quad + point-source control & 0.036 & 0.048 & 0.084 & 0.208 & 0.410 & 0.513 \\
\quad + finite source & 0.031 & 0.037 & 0.061 & 0.154 & 0.280 & 0.288 \\
\quad + finite source, pauses (rec.) & 0.033 & 0.050 & 0.097 & 0.224 & 0.330 & 0.333 \\
\qquad same recipe, seed 2 & 0.021 & 0.030 & 0.073 & 0.213 & 0.332 & 0.303 \\
\qquad same recipe, seed 3 & 0.034 & 0.058 & 0.132 & 0.276 & 0.414 & 0.375 \\

%% file: outputs/gulls_seed_table.tex
seed range & 2.7 & 0.041 & 0.042 & 0.029 & 0.017 & 3.9 & 0.016 & 0.022 & 0.028 & 0.015 \\
training (control $-$ gap aug.) & \textbf{-5.3} & \textbf{+0.059} & \textbf{+0.066} & +0.028 & +0.003 & \textbf{-4.9} & \textbf{+0.040} & \textbf{+0.038} & \textbf{+0.036} & +0.012 \\
finite source $-$ control & -1.5 & +0.021 & +0.030 & \textbf{+0.048} & \textbf{+0.049} & -1.0 & -0.015 & +0.010 & +0.012 & +0.015 \\
measured pauses $-$ random gaps & \textbf{-2.7} & \textbf{+0.058} & \textbf{+0.072} & \textbf{+0.058} & \textbf{+0.046} & -0.9 & \textbf{+0.038} & \textbf{+0.048} & \textbf{+0.034} & \textbf{+0.028} \\
rec.\ seed 1 $-$ finite source & +1.4 & +0.008 & +0.001 & -0.001 & -0.002 & +0.8 & \textbf{+0.024} & \textbf{+0.024} & +0.017 & \textbf{+0.016} \\
rec.\ seed 2 $-$ finite source & -0.2 & -0.033 & -0.041 & \textbf{-0.030} & \textbf{-0.019} & -1.7 & +0.008 & +0.002 & -0.011 & +0.000 \\
rec.\ seed 3 $-$ finite source & +2.5 & -0.032 & -0.032 & -0.019 & -0.010 & +2.2 & +0.012 & +0.002 & -0.004 & +0.007 \\

%% file: outputs/cascade_policy_table.tex
Onset: first detectable\tablenotemark{a} & 1.6 & $[1.0,\,2.6]$ & 89.0 & $+5.0$ \\
Onset: persistently detectable & 4.5 & $[3.4,\,6.0]$ & 89.0 & $+4.5$ \\
Onset: generator grid (7.2\,d) & 31.4 & $[28.6,\,34.3]$ & 89.0 & $+3.5$ \\
Grid: every 1\,d & 1.2 & $[0.7,\,2.1]$ & 88.7 & $+5.5$ \\
Grid: every 2\,d & 1.0 & $[0.5,\,1.8]$ & 88.4 & $+6.0$ \\
Rule: 2 consecutive crossings & 1.2 & $[0.7,\,2.1]$ & 86.1 & $+5.5$ \\
Rule: 3 consecutive crossings & 1.0 & $[0.5,\,1.8]$ & 84.3 & $+6.0$ \\
Rule: \texttt{NonPSPL} is argmax & 12.7 & $[10.8,\,14.9]$ & 96.0 & $+2.0$ \\
Bands: all three revealed & 1.0 & $[0.5,\,1.8]$ & 91.0 & $+7.0$